\documentclass[a4paper,11pt]{article}

\usepackage[a4paper,left=2.73cm,right=2.7cm,top=3cm,bottom=3.5cm]{geometry}
\usepackage{bbold}
\usepackage{amsfonts,amsmath,amssymb,tabstackengine}
\usepackage{mathtools,slashed}
\usepackage{tensor,mathtools,mathrsfs}
\usepackage[usenames, dvipsnames]{color}
\usepackage{array}
\usepackage{color, colortbl}
\definecolor{Gray}{gray}{0.95}

\usepackage{tikz}
\usetikzlibrary{arrows.meta,calc,decorations.markings,patterns}
\usepackage{hyphenat}

\usepackage[colorlinks=true,linktocpage=true,linkcolor=blue,citecolor=blue]{hyperref}
\usepackage{graphicx}
\usepackage{comment}

\addtocontents{toc}{\protect\setcounter{tocdepth}{3}}
\numberwithin{equation}{section}

\usepackage{color, colortbl,xcolor}

\begin{document}

\begin{titlepage}

\thispagestyle{empty}

\begin{center}

{\LARGE \textbf{\mbox{On the branes behind scale-separated AdS$_{3}$ flux vacua}\\[4mm] \mbox{in massless IIA and their M-theory uplift}}}

\vspace{40pt}

{\large \bf \'Alvaro Arboleya}$^{(1,2)}$ \,  \large{,} \,  {\large \bf Adolfo Guarino}$^{(1,2)}$

\vspace{8pt}

{\large \bf Clara Rold\'an-Dom\'inguez}$^{(3)(1,2)}$  \,  \large{,} \, {\large \bf Giuseppe Sudano}$^{(1,2)}$

\vspace{25pt}

{\normalsize  
${}^{1}$ Departamento de F\'isica, Universidad de Oviedo,\\
Avda. Federico Garc\'ia Lorca 18, 33007 Oviedo, Spain.}
\\[3mm]

{\normalsize  
${}^{2}$ Instituto Universitario de Ciencias y Tecnolog\'ias Espaciales de Asturias (ICTEA) \\
Calle de la Independencia 13, 33004 Oviedo, Spain.}
\\[3mm]

{\normalsize
${}^{3}$ PPGCosmo, Universidade Federal do Esp\'irito Santo\\ 29075-910 Vit\'oria, ES, Brasil.}
\\[10mm]

\texttt{arboleyaalvaro@uniovi.es}  \,\, ,  \,\,
\texttt{adolfo.guarino@uniovi.es}\\
\texttt{clara.dominguez@edu.ufes.br} \,\, , \,\, \texttt{gsudano1@gmail.com}  

\vspace{20pt}

\today

\vspace{20pt}

\abstract{\nohyphens{
We investigate the higher-dimensional brane origin of supersymmetric, weakly coupled, and scale-separated AdS$_3$ flux vacua arising from massless type IIA orientifold reductions on a T$^7$ orbifold with background fluxes and smeared sources. We establish the parametric decoupling of the massive spin-2 Kaluza--Klein tower, and derive an upper bound on the holographic spin-2 gap in terms of the central charge which is saturated by an exactly isotropic internal space. We construct a codimension-one D2-D4-D6-NS5 intersection interpolating between a locally Riemann-flat asymptotic region and an AdS$_3$ near-horizon region reproducing these vacua. We also construct its M-theory counterpart in terms of a codimension-one M2-M5-KK6 intersection and identify an obstruction to parametric control in eleven-dimensional supergravity. Finally, we show that the higher-dimensional Bianchi identities require a transfer of spacetime-filling source charge to domain-wall branes along the interpolation.
}}

\end{center}

\end{titlepage}

\tableofcontents

\hrulefill
\vspace{10pt}


\section{Motivation and summary of results}

The construction of anti-de Sitter (AdS) flux vacua with parametric scale separation represents an important problem in string theory. Such vacua are characterised by a hierarchy between the AdS curvature radius and the characteristic length scales of the internal compactification, potentially allowing for a lower-dimensional effective description in which the Kaluza--Klein (KK) excitations are parametrically heavier than the AdS scale. This hierarchy is also of particular interest from a holographic perspective. In the absence of scale separation, the KK spectrum is an essential ingredient in the holographic description of the dual conformal field theory (CFT), as the associated operators are not parametrically separated in conformal dimension from those dual to the light supergravity fields. Scale-separated AdS vacua, on the other hand, offer the intriguing possibility of realising non-trivial holographic CFTs whose low-lying operator spectrum and interactions can be understood entirely within a lower-dimensional gravitational framework, without explicit reference to either the KK tower or the geometry of the internal compactification manifold. Establishing this hierarchy in a controlled regime of weak string coupling and large internal volume is particularly challenging, due to the constraints imposed by the higher-dimensional equations of motion and the interplay between background fluxes and localised sources \cite{Gautason:2015tig}. In this context, orientifold planes and their negative-tension contributions have emerged as important ingredients in the construction of scale-separated vacua \cite{Tringas:2025uyg}.

Three-dimensional flux compactifications provide a simple setting in which to investigate these questions. Type IIA orientifolds on a possibly orbifolded seven-torus, $\,\textrm{T}^{7}$, with $H_{(3)}$ and $F_{(4)}$ fluxes were studied in \cite{Argurio:2002gv} and subsequently extended to internal spaces of G$_{2}$-holonomy in \cite{Farakos:2020phe,Farakos:2023nms,Farakos:2023wps}. Another type IIA construction, this time based on an internal
geometry admitting a reduced SU(3)-structure, was recently
introduced in \cite{Tringas:2026ncg} and further explored
in \cite{Cribiori:2026uaz}. Related constructions have also been explored in type IIB \cite{Emelin:2021gzx,Arboleya:2024vnp,VanHemelryck:2025qok,Arboleya:2025ocb,Arboleya:2025lwu,Arboleya:2025jko}, type I \cite{Miao:2025rgf} and heterotic string theory \cite{Tringas:2025bwe}. All these models (see \cite{Aikot:2026tzn} for a review) exhibit a rich interplay between moduli stabilisation, flux-induced tadpole cancellation conditions and parametric control. In particular, appropriate choices of flux quanta can lead to supersymmetric AdS$_3$ vacua at weak coupling and large internal volume, with an AdS$_{3}$ radius parametrically larger than all internal radii. However, establishing such hierarchies at the level of the vacuum expectation values of the moduli is only part of the story. A more complete understanding requires investigating the spectrum of higher-dimensional fluctuations and, ultimately, identifying the microscopic brane configurations underlying these flux vacua.

The latter question has revitalised the research programme, already initiated in \cite{Kounnas:2007dd,Koerber:2008rx}, of reconstructing AdS flux vacua as near-horizon limits of intersecting brane configurations, \textit{e.g.} \cite{Apers:2026lgi,Apers:2026ahu,Aggarwal:2026jan} (which follow the flux backtracking method of \cite{Apers:2025pon}) and \cite{Arboleya:2026irl} (which follows the original approach of \cite{Kounnas:2007dd}). From this perspective, the background fluxes supporting an AdS vacuum can be traced back to the charges of higher-dimensional branes, while the emergence of the AdS geometry is understood in terms of the near-horizon behaviour of the corresponding intersection. This approach offers a complementary description of flux compactifications, potentially revealing geometric and charge-conservation mechanisms that are not manifest in the lower-dimensional effective theory. In particular, it raises the question of how the spacetime-filling orientifold sources supporting scale-separated vacua can be accommodated within brane configurations that approach a (locally) Riemann-flat spacetime asymptotically.

In this work, we address these questions for a class of supersymmetric AdS$_3$ flux vacua arising from massless type IIA orientifold compactifications on an orbifold of $\,\textrm{T}^7$, in the presence of background Ramond–Ramond (RR) and Neveu–Schwarz–Neveu–Schwarz (NSNS) fluxes and smeared sources. We first characterise the supersymmetric AdS$_{3}$ flux  vacua and identify a regime in which weak coupling, large internal radii and parametric scale separation are simultaneously achieved. We then investigate transverse and traceless spin-2 fluctuations of the ten-dimensional metric. Exploiting the universal form of their internal mass operator \cite{Bachas:2011xa}, we determine the KK spin-2 spectrum and establish that all massive modes become parametrically heavy compared with the AdS$_{3}$ scale. Although this provides a direct spectral test of scale separation, the decoupling of the remaining KK sectors (ten-dimensional dilaton and gauge potentials) is left for future work. Furthermore, at fixed tadpole-constrained fluxes, we derive an upper bound on the spin-2 gap in terms of the holographic central charge, $\,\Delta_{\textrm{KK,min}}\lesssim c^{\frac{1}{6}}\,$, with the maximal parametric growth being realised by an isotropic scaling of the seven internal radii.

We then identify the higher-dimensional origin of these massless type IIA AdS$_3$ flux vacua in terms of a codimension-one D2-D4-D6-NS5 brane intersection. Following the approach of \cite{Kounnas:2007dd} and using the harmonic superposition principle of \cite{Tseytlin:1996bh}, we construct a class of ten-dimensional backgrounds that interpolate between a locally Riemann-flat asymptotic region and an AdS$_3$ near-horizon region reproducing the original flux vacua. We also uplift the supersymmetric AdS$_3$ flux vacua to eleven-dimensional (11D) supergravity, where the type IIA two-form flux is geometrised in terms of KK6 monopoles, and construct a codimension-one M2-M5-KK6 brane intersection that similarly interpolates between a locally Riemann-flat asymptotic region and a near-horizon region reproducing the uplifted AdS$_3$ flux vacua.

An important feature of these constructions concerns the fate of a spacetime-filling source charge along the interpolation: while a non-vanishing net orientifold charge is required to support the scale-separated AdS$_3$ vacua, this charge disappears in the asymptotic region. We show that the Bianchi identities require a transition region in which the variation of the spacetime-filling source charge is compensated by flux-weighted domain-wall brane currents along the interpolation between the near-horizon and asymptotic regions. In type IIA, these are D6- and/or NS5-branes, whereas their M-theory counterparts are M5-branes. This mechanism suggests a structural connection between the negative-tension sources supporting scale separation and the brane configurations responsible for completing the AdS region into an asymptotically (locally) Riemann-flat region.

The paper is organised as follows. In Section~\ref{sec:IIA_flux_compactification}, we describe the type IIA orientifold compactification, its supersymmetric AdS$_3$ vacua, the parametric regime of scale separation and the spin-2 KK spectrum. In Section~\ref{sec:IIA}, we construct the corresponding D2-D4-D6-NS5 intersection and analyse its near-horizon and asymptotic limits. Section~\ref{sec:11D} presents the M-theory uplift in terms of an M2-M5-KK6 intersection and examines its properties. Finally, in Section~\ref{sec:Discussion}, we discuss the asymptotic/near-horizon transition and its implications for the higher-dimensional interpretation of scale-separated AdS flux vacua. Two appendices provide technical details on the action, equations of motion and Bianchi identities for massless type IIA and eleven-dimensional supergravity in the presence of sources.

\section{The massless type IIA flux compactification}
\label{sec:IIA_flux_compactification}

In this section we work out the flux compactification of type IIA supergravity that gives rise to the minimal three-dimensional $\mathcal{N}=1$ supergravity studied in this work.\footnote{An alternative derivation of this type IIA flux compactification starts from the type IIB Scherk--Schwarz reduction of Section~4.3 of \cite{Arboleya:2026irl} and applies one T-duality along each of the three $\eta^{a}$ directions.} The internal space is an orbifold of the seven-torus $\,\textrm{T}^{7}$. The compactification includes background RR and NSNS fluxes, as well as spacetime-filling $\widetilde{\mathrm{O}p}$-planes and $\widetilde{\mathrm{D}p}$-branes.\footnote{We use tildes to distinguish these spacetime-filling sources from the domain-wall sources to be introduced later.} Table~\ref{tab:sources_IIA} summarises the spacetime-filling sources.

\subsection*{Internal space: the orbifold $\mathcal{M}_{7}=(\textrm{T}^{6}/\mathbb{Z}_{2}^{2}) \times \textrm{S}^{1}\,$}

We take a specific seven-dimensional orbifold, $\,\mathcal{M}_{7}=(\textrm{T}^{6}/\mathbb{Z}_{2}^{2}) \times \textrm{S}^{1}$, to be the internal space. On the covering seven-torus, we use dimensionless coordinates $\,y^{A}\sim y^{A}+2\pi$, with $\,A=1,\ldots,7$, and take $\,\eta^{A}=dy^{A}\,$ as a basis of one-forms. The generators of $\mathbb{Z}_{2}^{2}$ act on the coordinates by reflections without accompanying shifts and leave $\,y^{7}$, the coordinate along the $\,\mathrm{S}^{1}\,$ factor, invariant. Their induced action on the one-forms is given by
\begin{equation}
\label{T7-orbifold-action}
\begin{array}{rclclc}
\theta_{1} & : & \left(\eta^{1},\,\eta^{2},\,\eta^{3},\,\eta^{4},\,\eta^{5},\,\eta^{6},\,\eta^{7}\right) & \longmapsto & \left(-\eta^{1},\,-\eta^{2},\,-\eta^{3},\,-\eta^{4},\,\eta^{5},\,\eta^{6},\,\eta^{7}\right) & , \\[2mm]
\theta_{2} & : & \left(\eta^{1},\,\eta^{2},\,\eta^{3},\,\eta^{4},\,\eta^{5},\,\eta^{6},\,\eta^{7}\right) & \longmapsto & \left(\eta^{1},\,\eta^{2},\,-\eta^{3},\,-\eta^{4},\,-\eta^{5},\,-\eta^{6},\,\eta^{7}\right) & ,  \\[2mm]
\theta_{1} \, \theta_{2} & : & \left(\eta^{1},\,\eta^{2},\,\eta^{3},\,\eta^{4},\,\eta^{5},\,\eta^{6},\,\eta^{7}\right) & \longmapsto & \left(-\eta^{1},\,-\eta^{2},\,\eta^{3},\,\eta^{4},\,-\eta^{5},\,-\eta^{6},\,\eta^{7}\right)  & .
\end{array}
\end{equation}
The above reflections naturally induce the following splitting of the one-form basis elements
\begin{equation}
\eta^{A} = \{ \eta^{a} \,,\, \eta^{i} \,,\, \eta^{7} \} 
\hspace{10mm} \textrm{ with } \hspace{10mm}
a=1,3,5
\hspace{6mm} \textrm{ and } \hspace{6mm}
i=2,4,6 \ .
\end{equation}
The invariant forms on the covering torus determine the untwisted
cohomology of $\mathcal{M}_{7}$. The corresponding Betti numbers are
\begin{equation}
(b_{0},b_{1},b_{2},b_{3},b_{4},b_{5},b_{6},b_{7})
= (1,1,3,11,11,3,1,1) \ .
\end{equation}
Writing $\eta^{A_{1}\cdots A_{p}}
=\eta^{A_{1}}\wedge\cdots\wedge\eta^{A_{p}}$, the basis representatives for the untwisted cohomology classes $\,H^{p}(\mathcal{M}_{7})\,$ are given by
\begin{equation}
\label{Z2xZ2_invarian_forms}
\begin{array}{c|l}
p & \text{Basis representatives for } H^{p}(\mathcal{M}_{7}) \\
\hline
0 & 1 \\[1mm]
1 & \eta^{7} \\[1mm]
2 & \eta^{ai} \\[1mm]
3 & \eta^{abc}\,,\quad \eta^{ajk}\,,\quad \eta^{ijk}\,,\quad
    \eta^{ibc}\,,\quad \eta^{ai7} \\[1mm]
4 & \eta^{abc7}\,,\quad \eta^{ajk7}\,,\quad \eta^{ijk7}\,,\quad
    \eta^{ibc7}\,,\quad \eta^{aibj} \\[1mm]
5 & \eta^{aibj7} \\[1mm]
6 & \eta^{aibjck} \\[1mm]
7 & \eta^{1234567}
\end{array}
\end{equation}
where, for each index pattern, we retain one representative of every distinct wedge product up to sign. The internal space is a locally flat seven-dimensional orbifold of $\,\textrm{T}^7\,$
with discrete orbifold holonomy
$\,\mathbb{Z}_2^2\subset\textrm{SU}(3)$,
and hence admits a torsion-free $\textrm{SU}(3)$-structure
characterised by the distinguished one-form
$\eta^{7}$ and the forms $J$ and $\Omega$ introduced
in (\ref{v,J,Omega-forms_rigid}).

\subsection*{10D geometry and dilaton}

To perform the flux compactification, we start with an (unwarped) product Ansatz for the type IIA ten-dimensional metric (in string frame) of the form
\begin{equation}
\label{10D_metric}
ds_{10}^2 = \tau^{-2} \, ds_{3}^2 + ds_7^2 \ ,
\end{equation}
with $\,ds_{3}^2=g_{\mu\nu} \, dx^{\mu} \, dx^{\nu}\,$ being the line element of the $D=3$ external spacetime, and with
\begin{equation}
\label{ds7_metric}
ds_7^2 = \rho^2 \, \left( \sum_{m=1}^{6} \ell_{m}^2 \, \left(\eta^m\right)^{2} + \ell_{7}^2 \, \left(\eta^7\right)^{2} \right) \ ,
\end{equation}
being the one of the seven-dimensional internal space $\,\mathcal{M}_{7}=(\textrm{T}^{6}/\mathbb{Z}_{2}^{2}) \times \textrm{S}^{1}$. Note that we have introduced $\,\ell_{7}^{2}=(\ell_{1} \cdots \ell_{6})^{-2}$ so that the piece inside the parentheses in (\ref{ds7_metric}) has unit volume. The above Ansatz comprises eight real and $x$-dependent scalar fluctuations, commonly referred to as \textit{moduli}, which we will collectively denote
\begin{equation}
\label{dilatons}
\phi^{A}=\{\tau,\, \rho,\, \ell_1,\,\ell_2,\,\ell_3,\,\ell_4,\,\ell_5\,,\ell_6\} \ .
\end{equation}
The two scalars $\,\tau\,$ and $\,\rho\,$ in (\ref{10D_metric}) are universal moduli and determine the string coupling $\,g_{s}\,$ and the internal volume of the internal space as
\begin{equation}
\label{gs&vol7}
g_{s}^{2} = e^{2\Phi} =  \frac{\textrm{vol}_7}{\tau} 
\hspace{6mm} , \hspace{6mm} 
\textrm{vol}_7 = \rho^7 \ .
\end{equation}

\subsection*{Orientifolds and background fluxes}

\begin{table}[t]
\centering
\renewcommand{\arraystretch}{1.5}
\begin{tabular}{|c||cc||c||cc|cc|cc||c|}
\hline
 & $dt$ & $dx$ & $dR$ & $\eta^{1}$  & $\eta^{2}$ & $\eta^{3}$  & $\eta^{4}$ & $\eta^{5}$ & $\eta^{6}$ & $\eta^{7}$  \\
\hline
\hline
$\widetilde{\textrm{O}6}$/$\widetilde{\textrm{D}6}^{(1)}$   & $\times$ & $\times$ & $\times$  &   & $\times$  & $\times$ &  & $\times$ &  & $\times$  \\ 
$\widetilde{\textrm{O}6}$/$\widetilde{\textrm{D}6}^{(2)}$    & $\times$ & $\times$ & $\times$  & $\times$  &  &  & $\times$   & $\times$ &  & $\times$  \\
$\widetilde{\textrm{O}6}$/$\widetilde{\textrm{D}6}^{(3)}$   & $\times$ & $\times$ &  $\times$ &  $\times$ &   & $\times$ &  &   & $\times$  & $\times$  \\ 
\hline
\hline
$\widetilde{\textrm{O}4}$/$\widetilde{\textrm{D}4}^{(1)}$ & $\times$ & $\times$ & $\times$ &  $\times$ & $\times$  & &  &  &  &  \\ 
$\widetilde{\textrm{O}4}$/$\widetilde{\textrm{D}4}^{(2)}$ & $\times$ & $\times$ & $\times$ &  &  & $\times$  & $\times$  &  &  &   \\
$\widetilde{\textrm{O}4}$/$\widetilde{\textrm{D}4}^{(3)}$ & $\times$ & $\times$ & $\times$ &  &  &  &  & $\times$ & $\times$  &  \\
\hline
\hline
$\widetilde{\textrm{O}8}$/$\widetilde{\textrm{D}8}$ & $\times$ & $\times$ & $\times$  &  $\times$ & $\times$ & $\times$  & $\times$  & $\times$  & $\times$ &   \\
\hline
\end{tabular}
\caption{Type IIA spacetime-filling brane sources behind the AdS$_{3}$ flux vacua. Only the $\,\widetilde{\textrm{O}4}$/$\widetilde{\textrm{D}4}^{(1,2,3)}\,$ enter the non-zero tadpole cancellation conditions (\ref{Tadpole_O4/D4_123}).}
\label{tab:sources_IIA}
\end{table}

In addition to the orbifold symmetries in (\ref{T7-orbifold-action}) giving rise to the invariant forms in (\ref{Z2xZ2_invarian_forms}), we will consider seven different internal target space involutions 
\begin{equation}
\label{O4_orientifolds}
\begin{array}{rclclc}
\sigma_{\widetilde{\textrm{O}6}^{(1)}} & : & \left(\eta^{1},\,\eta^{2},\,\eta^{3},\,\eta^{4},\,\eta^{5},\,\eta^{6},\,\eta^{7}\right) & \longmapsto & \left(-\eta^{1},\,\eta^{2},\,\eta^{3},\,-\eta^{4},\,\eta^{5},\,-\eta^{6},\,\eta^{7}\right) & , \\[4mm]
\sigma_{\widetilde{\textrm{O}6}^{(2)}} & : & \left(\eta^{1},\,\eta^{2},\,\eta^{3},\,\eta^{4},\,\eta^{5},\,\eta^{6},\,\eta^{7}\right) & \longmapsto & \left(\eta^{1},\,-\eta^{2},\,-\eta^{3},\,\eta^{4},\,\eta^{5},\,-\eta^{6},\,\eta^{7}\right) & , \\[4mm]
\sigma_{\widetilde{\textrm{O}6}^{(3)}} & : & \left(\eta^{1},\,\eta^{2},\,\eta^{3},\,\eta^{4},\,\eta^{5},\,\eta^{6},\,\eta^{7}\right) & \longmapsto & \left(\eta^{1},\,-\eta^{2},\,\eta^{3},\,-\eta^{4},\,-\eta^{5},\,\eta^{6},\,\eta^{7}\right) & , \\[4mm]
\sigma_{\widetilde{\textrm{O}4}^{(1)}} & : & \left(\eta^{1},\,\eta^{2},\,\eta^{3},\,\eta^{4},\,\eta^{5},\,\eta^{6},\,\eta^{7}\right) & \longmapsto & \left(\eta^{1},\,\eta^{2},\,-\eta^{3},\,-\eta^{4},\,-\eta^{5},\,-\eta^{6},\,-\eta^{7}\right) & , \\[4mm]
\sigma_{\widetilde{\textrm{O}4}^{(2)}} & : & \left(\eta^{1},\,\eta^{2},\,\eta^{3},\,\eta^{4},\,\eta^{5},\,\eta^{6},\,\eta^{7}\right) & \longmapsto & \left(-\eta^{1},\,-\eta^{2},\,\eta^{3},\,\eta^{4},\,-\eta^{5},\,-\eta^{6},\,-\eta^{7}\right) & , \\[4mm]
\sigma_{\widetilde{\textrm{O}4}^{(3)}} & : & \left(\eta^{1},\,\eta^{2},\,\eta^{3},\,\eta^{4},\,\eta^{5},\,\eta^{6},\,\eta^{7}\right) & \longmapsto & \left(-\eta^{1},\,-\eta^{2},\,-\eta^{3},\,-\eta^{4},\,\eta^{5},\,\eta^{6},\,-\eta^{7}\right) & , \\[4mm]
\sigma_{\widetilde{\textrm{O}8}}  & : & \left(\eta^{1},\,\eta^{2},\,\eta^{3},\,\eta^{4},\,\eta^{5},\,\eta^{6},\,\eta^{7}\right) & \longmapsto & \left(\eta^{1},\,\eta^{2},\,\eta^{3},\,\eta^{4},\,\eta^{5},\,\eta^{6},\,-\eta^{7}\right) & ,
\end{array}
\end{equation}
each of which reflects the directions transverse to the associated $\widetilde{\textrm{O}p}$-plane in Table~\ref{tab:sources_IIA}. The parity of the type IIA fluxes under the seven $\,\mathcal{O}_{\mathbb{Z}_{2}}\,$ orientifold actions associated with such sources can be found, for example, in Sections~$3.6$, $3.4$ and $3.8$ of \cite{Arboleya:2024vnp}, whose conventions we follow here. For ease of comparison with Table~\ref{tab:sources_IIA}, we are denoting worldvolume directions by crosses $\,(\times)\,$ and transverse directions by gaps $\,(\Box)\,$. One then has that:

\begin{itemize}

\item \textbf{$\boldsymbol{\widetilde{\mathrm{O}6}}$-planes:} The $\,\mathcal{O}_{\mathbb{Z}_{2}} = \Omega_{p} \, \sigma_{\widetilde{\textrm{O}6}}\,$ orientifold action allows for the following flux components: $\,F_{\times \Box}\,$ in $\,F_{(2)}\,$; $\,F_{\times \times \times \times}\,$ and $\,F_{\times \times \Box \Box}\,$ in $\,F_{(4)}\,$; $\,F_{\times \times \times \Box \Box \Box}\,$ in $\,F_{(6)}\,$; $\,H_{\times \times \Box}\,$ and $\,H_{\Box \Box \Box}\,$ in $\,H_{(3)}\,$.

\item \textbf{$\boldsymbol{\widetilde{\mathrm{O}4}}$-planes:} The $\,\mathcal{O}_{\mathbb{Z}_{2}} = \Omega_{p} \, (-1)^{F_{L}} \, \sigma_{\widetilde{\textrm{O}4}}\,$ orientifold action allows for the following flux components: $\,F_{\times \times}\,$ and $\,F_{\Box \Box}\,$ in $\,F_{(2)}\,$; $\,F_{\times \Box \Box \Box}\,$ in $\,F_{(4)}\,$; $\,F_{\times \times \Box \Box \Box \Box}\,$ in $\,F_{(6)}\,$; $\,H_{\times \times \Box}\,$ and $\,H_{\Box \Box \Box}\,$ in $\,H_{(3)}\,$.

\item \textbf{$\boldsymbol{\widetilde{\mathrm{O}8}}$-plane:} The $\,\mathcal{O}_{\mathbb{Z}_{2}} = \Omega_{p} \, (-1)^{F_{L}} \, \sigma_{\widetilde{\textrm{O}8}}\,$ orientifold action allows for the following flux components: $\,F_{\times \times}\,$ in $\,F_{(2)}\,$; $\,F_{\times \times \times \Box}\,$ in $\,F_{(4)}\,$; $\,F_{\times \times \times \times \times \times}\,$ in $\,F_{(6)}\,$; $\,H_{\times \times \Box}\,$ in $\,H_{(3)}\,$.

\end{itemize}

\noindent Putting everything  together, the only flux components which are permitted by both the orbifold symmetries in (\ref{T7-orbifold-action}) and the seven orientifold actions, $\mathcal{O}_{\mathbb{Z}_{2}}$'s,  associated with the $\widetilde{\textrm{O}p}$-planes in Table~\ref{tab:sources_IIA} are
\begin{equation}
\label{IIA_fluxes_F}
\begin{array}{rcl}
F_{(0)} &=& 0 \ , \\[4mm]
F_{(2)} &=& f_{21} \, \eta^{12} + f_{22} \, \eta^{34} + f_{23} \, \eta^{56}  \ , \\[4mm]
F_{(4)} &=& f_{41} \, \eta^{2467} - f_{42} \, \eta^{2357} - f_{43} \, \eta^{4517} - f_{44} \, \eta^{6137} \ , \\[4mm]
F_{(6)} &=& f_{6} \, \eta^{123456} \ ,
\end{array}
\end{equation}
together with\footnote{This flux content is similar to the compactification investigated in \cite{Tringas:2026ncg}. However, instead of being a flat seven-dimensional orbifold, the internal space in \cite{Tringas:2026ncg} is of the form $\mathcal{M}_{7}=(\mathcal{M}_{6} \times \textrm{S}^{1})/\mathbb{Z}_{2}$ where $\mathcal{M}_{6}$ has an Iwasawa-type $\textrm{SU}(3)$ structure.}
\begin{equation}
\label{IIA_fluxes_H}
H_{(3)} =  h_{1}  \, \eta^{127} +  h_{2}  \, \eta^{347}  +  h_{3}  \, \eta^{567}  \ .
\end{equation}
The above set (\ref{IIA_fluxes_F})-(\ref{IIA_fluxes_H}) of constant background fluxes gives rise to a very restricted set of flux-induced tadpoles for the sources in Table \ref{tab:sources_IIA}. As a matter of fact, the Bianchi identities for $\widetilde{\textrm{O}6}$/$\widetilde{\textrm{D}6}^{(1,2,3)}$ and $\widetilde{\textrm{O}8}$/$\widetilde{\textrm{D}8}$ sources are
\begin{eqnarray}
\label{tapoles_D6_D8}
dF_{(2)}- H_{(3)} \wedge F_{(0)} = 0
\hspace{8mm} \textrm{ and }  \hspace{8mm} dF_{(0)} = 0 \ .
\end{eqnarray}
Non-vanishing tadpole cancellation conditions can only be obtained for the $\widetilde{\textrm{O}4}$/$\widetilde{\textrm{D}4}^{(1,2,3)}$ sources since $dF_{(4)}- H_{(3)} \wedge F_{(2)} \neq 0$. In particular, for constant fluxes, one finds
\begin{equation}
\label{Tadpole_O4/D4_123}
\begin{array}{rclcl}
\left. (H_{(3)} \wedge F_{(2)}) \right|_{34567} & = &   h_{2} \, f_{23} + h_{3} \, f_{22}  &=& 2\kappa_{10}^{2} \,  T_{\textrm{D}4} \, \big(N_{\widetilde{\textrm{O}4}^{(1)}} - N_{\widetilde{\textrm{D}4}^{(1)}} \big) \ , \\[3mm]
\left. (H_{(3)} \wedge F_{(2)}) \right|_{12567} & = &  h_{3} \, f_{21} + h_{1} \, f_{23} &=& 2\kappa_{10}^{2} \,  T_{\textrm{D}4} \, \big(N_{\widetilde{\textrm{O}4}^{(2)}} - N_{\widetilde{\textrm{D}4}^{(2)}} \big) \ ,\\[3mm]
\left. (H_{(3)} \wedge F_{(2)}) \right|_{12347} & = &  h_{1} \, f_{22} + h_{2} \, f_{21} &=& 2\kappa_{10}^{2} \,  T_{\textrm{D}4} \, \big(N_{\widetilde{\textrm{O}4}^{(3)}} - N_{\widetilde{\textrm{D}4}^{(3)}} \big) \ .
\end{array}
\end{equation}
Let us notice that the fluxes $\,(f_{41},f_{42}, f_{43}, f_{44})\,$ and $\,f_{6}\,$ do not appear in the tadpole cancellation conditions (\ref{Tadpole_O4/D4_123}): they are \textit{unrestricted} and can be taken arbitrarily large. As we will see in a moment, these fluxes will control the hierarchy of scales in the flux vacua.

\subsection{The 3D Lagrangian}

The action of type IIA supergravity compactified on a seven-dimensional orbifold can be obtained by dimensionally reducing the action (\ref{action_IIA}) in the presence of the fluxes (\ref{IIA_fluxes_F})-(\ref{IIA_fluxes_H}). Including the Dirac--Born--Infeld (DBI) terms for the brane sources in Table~\ref{tab:sources_IIA} gives rise to an $\,\mathcal{N}=1\,$, $\,D=3\,$ supergravity model with an action
\begin{equation}
\label{S_3D}
S_{\text{3D}} \,\,=\,\, \frac{1}{2\kappa_{3}^2}\int dx^3\sqrt{-g}\,\Big(R+ L_{\textrm{kin}} - V\,\Big) \ .
\end{equation}
The kinetic terms for the scalar fields in (\ref{dilatons}) are
\begin{equation}
\label{Kinetic_matrix}
L_{\textrm{kin}} = - K_{AB}(\partial\phi^A)(\partial\phi^B)  = - \frac{(\partial\tau)^2}{\tau^2} - 7 \frac{(\partial\rho)^2}{\rho^2} - \sum_{m,n=1}^{6}(1+\delta_{mn})\frac{(\partial \ell_m)(\partial \ell_n)}{\ell_m\,\ell_n}  \ ,
\end{equation}
whereas the scalar potential $\,V\,$ can be obtained from a real superpotential $\,W\,$ using the $\,\mathcal{N}=1\,$ formula
\begin{equation}
\label{V_from_W}
V = K^{AB} \, \left(\frac{\partial W}{\partial\phi^A}\right) \, \left(\frac{\partial W}{\partial\phi^B}\right) - 2 \, W^2 \ ,
\end{equation}
where $\,K^{AB}\,$ is the inverse of the kinetic matrix in (\ref{Kinetic_matrix}). For the gauge fluxes in (\ref{IIA_fluxes_F})-(\ref{IIA_fluxes_H}) one finds the superpotential
\begin{equation}
\label{W_model}
\begin{array}{rcl}
2 \, W &=& \dfrac{f_{6}}{\tau^{\frac{3}{2}} \, \rho^{\frac{5}{2}} \, \ell_{123456}}  + \dfrac{1}{\tau^{\frac{3}{2}} \, \rho^{\frac{1}{2}}} \Big ( 
f_{41} \, \ell_{135}
+ f_{42} \, \ell_{146} 
+ f_{43} \, \ell_{236} 
+ f_{44} \, \ell_{245} \Big )  \\[4mm]
& + & 
\dfrac{\rho^{\frac{3}{2}}}{\tau^{\frac{3}{2}}} \, \Big ( \dfrac{f_{21}}{\ell_{12}}
+ \dfrac{f_{22}}{\ell_{34}}
+ \dfrac{f_{23}}{\ell_{56}}
\Big ) + \dfrac{1}{\tau \, \rho^3} \Big ( h_1 \, \ell_{3456} + h_{2} \, \ell_{1256} + h_{3} \, \ell_{1234}  \Big ) \ ,
\end{array}
\end{equation}
where we have introduced the shorthand notation $\,\ell_{12} \equiv \ell_{1}\ell_{2}$, $\,\ell_{146} \equiv \ell_{1}\ell_{4}\ell_{6}$, etc. Then, plugging (\ref{W_model}) into (\ref{V_from_W}) produces the scalar potential
\begin{equation}
\label{V_N1}
\begin{array}{rcl}
2 \, V &=& \dfrac{f_{6}^{2}}{\tau^{3} \, \rho^{5} \, \ell_{123456}^2} + \dfrac{1}{\tau^{3} \, \rho} \Big [ \,\, f_{41}^{2} \, \ell_{135}^{2} 
+ f_{42}^{2} \, \ell_{146}^{2} 
+ f_{43}^{2} \, \ell_{236}^{2} 
+ f_{44}^{2} \, \ell_{245}^{2} \,\, 
\Big ] \\[4mm] 
& + & 
\dfrac{\rho^{3}}{\tau^{3}} \,\, 
\left [ \,\,
\dfrac{f_{21}^{2}}{\ell_{12}^{2}}
+ \dfrac{f_{22}^{2}}{\ell_{34}^{2}}
+ \dfrac{f_{23}^{2}}{\ell_{56}^{2}} \,\,
\right ] + \dfrac{1}{\tau^{2} \rho^{6}} \,\,
\Big [\,\,
h_1^2 \, \ell_{3456}^2 + h_{2}^2 \, \ell_{1256}^2 + h_{3}^2 \, \ell_{1234}^2 \,\,
\Big ] \\[4mm]
& - &
\dfrac{2}{\tau^{\frac{5}{2}} \, \rho^{\frac{3}{2}}}  \,\, \Big[ \,\, \big( h_{2} \, f_{23} + h_{3} \, f_{22} \big) \, \ell_{12}
+ \, \big( h_{3} \, f_{21} + h_{1} \, f_{23}  \big) \, \ell_{34} 
+
\big( h_{1} \, f_{22} + h_{2} \, f_{21} \big) \, \ell_{56}
\,\,  \Big] \ .
\end{array}
\end{equation}
The first line of (\ref{V_N1}) accounts for the dimensional reduction of the $|F_{(6)}|^{2}$ and $|F_{(4)}|^{2}$ terms in the ten-dimensional bulk action, whereas the second line comes from the reduction of the $|F_{(2)}|^{2}$ and $|H_{(3)}|^{2}$ terms. The terms in the last line arise from the dimensional reduction of the DBI action for the $\widetilde{\mathrm{O}4}/\widetilde{\mathrm{D}4}^{(1,2,3)}$ sources listed in Table~\ref{tab:sources_IIA}. Each term matches the corresponding flux combination in the tadpole cancellation conditions~\eqref{Tadpole_O4/D4_123}.

\subsection{Supersymmetric AdS$_{3}$ flux vacua}
\label{sec:SUSY_vacua}

The following sign assignments for the flux parameters ensure the existence of supersymmetric AdS$_{3}$ flux vacua
\begin{equation}
\label{fluxes_unrestricted}
f_{6} \,<\, 0
\hspace{10mm} \textrm{ and } \hspace{10mm}
\left(f_{41} \,,\, f_{42}  \,,\, f_{43}  \,,\, f_{44}  \right) \,<\, 0 \ ,
\end{equation}
together with
\begin{equation}
\label{fluxes_restricted}
\left(f_{21}  \,,\, f_{22}  \,,\, f_{23} \right) \,>\, 0
\hspace{10mm} \textrm{ and } \hspace{10mm}
\left(h_{1}  \,,\, h_{2}  \,,\, h_{3} \right) \,>\, 0 \ .
\end{equation}
Importantly, the sign assignments in (\ref{fluxes_restricted}), together with the tadpole cancellation conditions in (\ref{Tadpole_O4/D4_123}), ensure that each of the three spacetime-filling $\,\widetilde{\mathrm{O}4}/\widetilde{\mathrm{D}4}^{(1,2,3)}$ sources carries a net negative charge and tension. In other words, $\,\widetilde{\mathrm{O}4}$-planes dominate over $\,\widetilde{\mathrm{D}4}$-branes.

In order to express the vacuum expectation values (VEVs) of the moduli compactly, we introduce an auxiliary quantity, $x$, defined as the positive root\footnote{The existence and uniqueness of the positive
solution to \eqref{rational_equation} follow from the fact that the
function $\sum_{i=1}^{3}2h_i x/P_i(x)$ is strictly
monotonically increasing for $x>0$, interpolating between
$0$ as $x\to 0$ and $2$ as $x\to\infty$.
It therefore equals unity at precisely one positive
value of $x$.} of the algebraic equation 
\begin{equation}
\label{rational_equation}
\frac{h_1}{P_{1}(x)} + \frac{h_2}{P_{2}(x)} +
 \frac{h_3}{P_{3}(x)}   = \frac{1}{2x} \ ,
\end{equation}
where
\begin{eqnarray}
\label{P1P2P3}
P_{1}(x) = f_{21} + 3 \,  h_1 \, x
\quad, \quad
P_{2}(x) = f_{22} + 3 \,  h_2 \, x
\quad, \quad
P_{3}(x) = f_{23} + 3 \,  h_3 \, x \ ,
\end{eqnarray}
and denote their product by
\begin{equation}
P(x) = P_{1}(x) \, P_{2}(x) \, P_{3}(x)  \ .
\end{equation}

In supersymmetric flux vacua, the moduli are stabilised at critical points of the $\mathcal{N}=1$ superpotential~\eqref{W_model}. In terms of the quantities defined above, their vacuum expectation values are
\begin{equation}
\label{VEVs_8_moduli}
\begin{array}{c}
\tau^4 = - \dfrac{2^{7} \, (6x)^8}{P(x)^5} (f_{41} \, f_{42} \, f_{43}\,f_{44}\,f_{6})^3 
\hspace{8mm} , \hspace{8mm}
\rho^{28} = - \dfrac{2^9 \, f_{41} \, f_{42} \, f_{43} \, f_{44} \, f_{6}^5}
{P(x)^3} \ , \\[6mm]
\ell_{1}^2 = \left( \dfrac{f_{43} \, f_{44}}{f_{42} \, f_{41}}\right) \ell_{2}^2 = \dfrac{ (6 x)^2}{P_{2}(x)P_{3}(x)} \, f_{43} \, f_{44} \, \dfrac{\rho^5}{\tau} \ , \\[6mm]
\ell_{3}^2 = \left( \dfrac{f_{42} \, f_{44}}{f_{43} \, f_{41}}\right) \ell_{4}^2 = \dfrac{(6 x)^2}{P_{1}(x)P_{3}(x)} \, f_{42} \, f_{44} \, \dfrac{\rho^5}{\tau} \ , \\[6mm]
\ell_{5}^2 = \left( \dfrac{f_{42} \, f_{43}}{f_{44} \, f_{41}}\right) \ell_{6}^2 = \dfrac{(6 x)^2}{P_{1}(x)P_{2}(x)} \, f_{42} \, f_{43}\, \dfrac{\rho^5}{\tau} \ .
\end{array}
\end{equation}
The vacuum energy at these supersymmetric flux vacua takes the form
\begin{equation}
\label{vacuum_energy}
V_{*} = - \dfrac{1}{2^{7}}  \dfrac{P(x)^4}{(6x)^6 }  \left( \dfrac{1}{f_{41} \, f_{42} \, f_{43} \, f_{44} \, f_{6}} \right)^{2}  < 0 \ ,
\end{equation}
which then corresponds to AdS$_{3}$ flux vacua with radius $\,L^2 \equiv -\frac{2}{V_{*}}$. From this, using the Brown--Henneaux formula \cite{Brown:1986nw}, the central charge $\,c\,$ of the would-be dual CFT$_2$ reads
\begin{equation}
\label{central_charge}
c = \frac{3L}{2G_3} = \frac{24\,(6x)^3}{G_3\,P(x)^2}\left| f_{41} \, f_{42} \, f_{43} \, f_{44} \, f_{6} \right| \ ,
\end{equation}
where $G_3$ denotes the three-dimensional Newton constant. Note that $\,c\,$ is linear in the product of the tadpole-unrestricted fluxes. As we will see in Section \ref{sec:IIA}, these fluxes are associated with domain-wall D4$^{(1,2,3,4)}$ and D2 branes (see Table~\ref{tab:DW-branes_IIA}) that play the role of ``color'' branes (a large-$N$ limit can be taken) in the brane intersection underlying the AdS$_{3}$ flux vacua.

Finally, a direct evaluation of the eight normalised moduli masses shows that six of them are independent of all flux parameters and are given by $m^{2}L^{2}=8$. Their dual conformal dimensions are therefore $\Delta=4$, where $\Delta$ is the larger root of $m^{2}L^{2}=\Delta(\Delta-2)$. The other two masses depend only on the fluxes in~\eqref{fluxes_restricted}, which are restricted by the tadpole cancellation conditions~\eqref{Tadpole_O4/D4_123}, and the associated $\Delta$'s are
\begin{equation}
\label{Deltas_non_universal}
\Delta_{\pm}=1+\left|4\pm\sqrt{\delta}\right| 
\hspace{8mm}  \textrm{ with } \hspace{8mm} 
\delta =  1 + 32 \sum_{i=1}^{3} \left (\frac{f_{2i}}{P_i (x)} - \frac{1}{2}  \right )^2 \ .
\end{equation}
The freedom in choosing the tadpole-constrained fluxes allows one to avoid potentially problematic extremal ($n=0$) and over-extremal ($n>0$) alignments \cite{Bobev:2025yxp}, characterised by $\,\Delta_i+\Delta_j=\Delta_k-2n\,$, with $\,n\in\mathbb{N}\,$. Whenever such alignments occur, their implications for holographic correlators depend on the corresponding interaction vertices, whose analysis is beyond the scope of the present work. We also note in passing that, within the allowed range\footnote{Using (\ref{rational_equation}), the ratios $q_i\equiv f_{2i}/P_i(x)$ satisfy $0<q_i<1$ and $\sum_i q_i=3/2$, from which the bound $1\leq\delta<17$ follows. The minimum is obtained when $q_1=q_2=q_3=1/2$.} $\,1\leq\delta<17\,$, two particularly interesting values are $\delta=9$, at which one of the scalar fields becomes massless at the quadratic level, and $\delta=16$, at which its mass saturates the Breitenlohner--Freedman (BF) bound. Throughout the range $\,9<\delta<17\,$, this scalar is tachyonic but perturbatively stable, since its normalised mass $\,m_-^2 L^2=-1+(4-\sqrt{\delta})^2\,$ never violates the BF bound, in agreement with the supersymmetric nature of the AdS$_3$ flux vacua.

\subsection{Weak-coupling regime and scale separation}
\label{sec:scale_separation_IIA}

The supersymmetric AdS$_{3}$ flux vacua in (\ref{VEVs_8_moduli}) are compatible with a parametrically-controlled regime of weak coupling, large internal volume, and scale separation between the external spacetime and the (overall size of) internal space by appropriately scaling the unrestricted flux parameters $\,(f_{41},f_{42},f_{43},f_{44})\,$ and $\,f_{6}$. The moduli VEVs in (\ref{VEVs_8_moduli}) set the characteristic size of the internal space, $\,L_{7}$, and the string coupling constant, $\,g_{s}$, to be

\begin{equation}
\label{L7&gs_VEV}
L_{7} \equiv (\textrm{vol}_{7})^{\frac{1}{7}} =  \left(- 2^9 \, \dfrac{f_{41} \, f_{42} \, f_{43} \, f_{44} \, f_{6}^{5}}{P(x)^3} \right)^\frac{1}{28}
\hspace{4mm} \textrm{ and } \hspace{4mm}
g_{s}^{2} = \dfrac{1}{18 \, x^2} \left(- \dfrac{P(x)}{2} \, \dfrac{f_{6}}{f_{41} \, f_{42} \, f_{43} \, f_{44} } \right)^\frac{1}{2}  \ ,
\end{equation}
whereas the characteristic length of the three-dimensional external spacetime, $\,L_{3}$, reads
\begin{equation}
\label{L3_VEV}
L_{3} \equiv \tau^{-1} \, L =  24 \, x \,  \left( -\, \dfrac{2 \, f_{41} \, f_{42} \, f_{43} \, f_{44}\, f_{6}}{P(x)^3} \right)^\frac{1}{4} \ . 
\end{equation}
Using (\ref{L7&gs_VEV}) and (\ref{L3_VEV}), the holographic central charge in (\ref{central_charge}) can alternatively be expressed as
\begin{equation}
\label{central_charge_L3_L7_gs}
c = \frac{3}{2G_3}\left(\frac{L_3}{L_7}\right)\frac{L_7^8}{g_s^2} \ .
\end{equation}
This expression makes manifest how scale separation, $L_{3} \gg L_{7}$, large internal volume, $L_{7} \gg 1$, and weak string coupling, $g_{s} \ll 1$, all contribute to the growth of the central charge.

In order to identify a scale-separated regime, let us consider integer-valued flux parameters of the form
\begin{equation}
\label{scalings_N}
|f_{41}| \sim N^{\alpha_{1}} 
\,\,\,,\,\,\,
|f_{42}|\sim N^{\alpha_{2}}\,\,\,,\,\,\, |f_{43}|\sim N^{\alpha_{3}} \,\,\,,\,\,\, |f_{44}| \sim N^{\alpha_{4}}
\hspace{8mm} \textrm{ and } \hspace{8mm}
|f_{6}| \sim N^{\beta} \ ,
\end{equation}
with $\,N\,$ being a scaling parameter to be taken in the large-$N$ limit and with strictly positive exponents $\,\alpha_{1,2,3,4} \,,\,\beta \,>\, 0$. Substituting (\ref{scalings_N}) into (\ref{L7&gs_VEV}) and (\ref{L3_VEV}) gives
\begin{equation}
g_{s}^{2} \sim N^{-\frac{\alpha-\beta}{2}} 
\hspace{10mm} , \hspace{10mm}
L_{7} \sim N^{\frac{\alpha + 5 \beta}{28}}
\hspace{10mm} , \hspace{10mm}
\dfrac{L_{3}}{L_{7}} \sim N^{\frac{3\alpha + \beta}{14}} \ ,
\end{equation}
where $\alpha \equiv \alpha_{1} + \alpha_{2} + \alpha_{3} + \alpha_{4}$. A weakly-coupled regime with large internal volume and scale separation between the internal and external spacetimes is achieved in the limit $\,N \gg 1 \,$ if 
\begin{equation}
\alpha > \beta \ .
\end{equation}
An evaluation of the seven radii in the internal geometry gives
\begin{equation}
\begin{array}{llll}
\label{rescalings_1-6}
\rho \, \ell_{1} \sim N^{\frac{\beta + (\alpha - 2\alpha_{1} - 2\alpha_2)}{4}}
&\hspace{10mm} , \hspace{10mm} &
\dfrac{L_{3}}{\rho \, \ell_{1}} \sim N^{\frac{\alpha_{1}+\alpha_2}{2}} & , \\[4mm]
\rho \, \ell_{2} \sim N^{\frac{\beta - ( \alpha - 2\alpha_{1} - 2\alpha_{2})}{4}}
& \hspace{10mm} , \hspace{10mm} & 
\dfrac{L_{3}}{\rho \, \ell_{2}} \sim N^{\frac{\alpha-\alpha_{1}-\alpha_{2}}{2}} & ,
\end{array}
\end{equation}
and similarly for $\,(\rho \, \ell_{3} \, , \, \rho \, \ell_{4})\,$ upon exchanging $\,\alpha_{2} \leftrightarrow \alpha_{3}\,$; and also for $\,(\rho \, \ell_{5} \,,\, \rho \, \ell_{6})\,$ upon exchanging $\,\alpha_{2} \leftrightarrow \alpha_{4}$. For the seventh internal direction, we obtain
\begin{equation}
\label{rescalings_7}
\rho \, \ell_{7} \sim  N^{\frac{\alpha-\beta}{4}}
\hspace{10mm} , \hspace{10mm} 
\dfrac{L_{3}}{\rho \, \ell_{7}} \sim N^{\frac{\beta}{2}} \ . 
\end{equation}
For strictly positive scaling exponents as in (\ref{scalings_N}), scale separation between the AdS$_3$ radius and each of the seven internal radii is automatically achieved. Requiring, in addition, weak string coupling and all internal radii to become parametrically large yields the necessary and sufficient condition
\begin{equation}
\alpha >  \beta   > \max_{i=2,3,4} \left|\alpha - 2\alpha_{1} - 2\alpha_i\right|   \ .
\end{equation}
This defines a non-empty region in the space of scaling exponents for which $\,g_{s}^{2} \ll 1$, $\,\rho \, \ell_{A} \gg 1\,$ and $\,L_{3} \gg \rho \, \ell_{A}\,$ (for all $\,A=1,\ldots,7$). Namely, all internal radii become parametrically large and the AdS$_{3}$ radius grows faster than every internal radius.

\subsubsection*{The isotropic case}

Although the resulting scalings in (\ref{rescalings_1-6})-(\ref{rescalings_7}) are in general anisotropic, the particular choice
\begin{equation}
\label{isotropic_condition}
\alpha_{1,2,3,4} = \frac{\beta}{2} \ ,  
\end{equation}
gives rise to an isotropic scaling of the seven internal radii. In this respect, our flux vacua provide an explicit supersymmetric realisation of the isotropic scale-separated regime identified in Section~$5.2.2$ of \cite{Tringas:2025uyg} for compactifications with leading $\widetilde{\textrm{O}4}$-plane contributions. The obstruction to isotropic scale separation discussed therein does not apply to our construction, since it assumes a leading contribution from the internal curvature, whereas our type IIA compactification is based on a locally flat internal geometry.

We now show that parametric scale separation can be achieved even in flux vacua with an exactly isotropic internal geometry. To this end, let us consider the following symmetric choice of tadpole-constrained integer fluxes
\begin{equation}
f_{21}=f_{22}=f_{23}=f>0
\qquad , \qquad
h_1=h_2=h_3=h > 0 \ .
\end{equation}
The positive root of (\ref{rational_equation}) is then given by $\,x=f/(3h)\,$ yielding $\,P_1(x)=P_2(x)=P_3(x)=2f$. Taking the unrestricted fluxes to be
\begin{equation}
f_{41}=f_{42}=f_{43}=f_{44} = - f N 
\qquad , \qquad
f_{6} = -f N^2 \ ,
\end{equation}
with $N\in\mathbb{N}$, which obey (\ref{isotropic_condition}), one finds that all seven internal radii coincide
exactly. More concretely,
\begin{equation}
g_s^2=\frac{h^2}{f^2N} 
\qquad , \qquad 
L_7 = N^{\frac{1}{2}} 
\qquad , \qquad 
L_3=\frac{2N^{\frac{3}{2}}}{h} 
\qquad , \qquad 
\frac{\rho\,\ell_A}{L_3}=\frac{h}{2N} \ ,
\end{equation}
for all $A=1,\ldots,7$. Thus, weak string coupling, large internal radii
and parametric scale separation are simultaneously
achieved in an exactly isotropic internal geometry. We will come back to this example in the next section.

\subsection{Kaluza-Klein spin-2 modes}

Following the argument of \cite{Bachas:2011xa} -- which remains valid in the case of three external spacetime dimensions with smeared $\widetilde{\textrm{O}4}$/$\widetilde{\textrm{D}4}^{(1,2,3)}$ spacetime-filling sources\footnote{The source smearing
forms are held fixed, while the variation of the induced worldvolume
metric in the DBI action is retained.} -- the mass spectrum of transverse and traceless spin-$2$ fluctuations around a (generically) warped background metric of the form
\begin{eqnarray}
\label{10D_metric_KK}
ds_{10}^{2} = \tau^{-2}(y) \, \bar{g}_{\mu\nu}(x) \, dx^{\mu} \, dx^{\nu} + \bar{g}_{AB}(y) \, dy^{A} \, dy^{B} \ ,
\end{eqnarray}
is encoded in the Laplace equation on the internal space\footnote{Although the universal spin-2 mass operator is formulated in the ten-dimensional Einstein frame, the constant dilaton of the flux vacua ensures that the normalised masses $m^{2}_{\textrm{spin-}2} \, L^{2}$ are insensitive to the Weyl rescaling relating the Einstein and string frame metrics.}
\begin{eqnarray}
\label{Laplace_eq}
\square_{\textrm{spin-}2} \, \psi \equiv \frac{\tau^{D-2}}{\sqrt{|\bar{g}|}}  \partial_{A} \left( \tau^{-D} \, \sqrt{|\bar{g}|} \, \bar{g}^{AB} \, \partial_{B}\psi \right) = - m^{2}_{\textrm{spin-}2} \, \psi\ , 
\end{eqnarray}
where $\,\psi(y)\,$ is a function on the internal space, and $D$ is the number of external spacetime dimensions, namely, $\,\mu=0,\ldots,D-1$.

For the supersymmetric AdS$_{3}$ flux vacua of Section~\ref{sec:SUSY_vacua}, the ten-dimensional metric \eqref{10D_metric} takes the form \eqref{10D_metric_KK}, with a constant warp factor $\,\tau\,$ and a constant internal metric parameterised by $\,\rho\,$ and $\,\ell_{m}$. The vacuum expectation values of these moduli are given in~\eqref{VEVs_8_moduli}. The eigenfunctions of the Laplace equation (\ref{Laplace_eq}) are plane waves\footnote{More precisely, the true eigenfunctions, $\,\psi_{\vec{\mathfrak{n}}}\,$, must satisfy the orbifold and orientifold reflections, so that $\,\vec{\mathfrak{n}}\,$ labels an orbit of torus momenta $\,\vec{n}\,$ related by the reflections. This means that the true eigenfunctions are generally a sum of plane waves belonging to the same reflection orbit, rather than a single plane wave. Nevertheless, since the orbifold/orientifold reflections flip signs of some entries of $\vec{n}$, all the momenta in the same orbit share the same eigenvalue which is determined by the quadratic form \eqref{mass_formula}. In particular, for any momentum vector $\vec{n}\in\mathbb{Z}^7$, the eigenfunction $\psi_{\vec{n}}=\prod_{A=1}^{7}\cos(n_A y^A)$ is invariant under all the orbifold and orientifold reflections and has the eigenvalue determined by (\ref{mass_formula}).} $\,\psi_{\vec{n}} = e^{i \, \vec{n} \cdot \vec{y}}\,$ labelled by a momentum vector $\,\vec{n}=(n_{1}, n_{2}, \ldots, n_{7})\,$ with $n_{A} \in \mathbb{Z}$. The corresponding normalised mass takes the simple form
\begin{eqnarray}
\label{mass_formula}
m^{2}_{\textrm{spin-}2} \, L^{2}  \,=\,  \tau^{-2} \, L^{2} \, |\vec{n}|^{2} \,=\,  L_{3}^{2} \, |\vec{n}|^{2}
\hspace{8mm} \textrm{ with } \hspace{8mm}
|\vec{n}|^{2} = \bar{g}^{AB} \, n_{A} \, n_{B} = \displaystyle \sum_{A=1}^{7} \frac{n_{A}^{2}}{\left(\rho \, \ell_{A} \right)^{2}} \ ,
\end{eqnarray}
and depends, as expected in a torus compactification, on the seven ratios $\,L_{3}/(\rho \, \ell_{A})$. The zero-mode, $\vec{n}=0$, corresponds to the massless three-dimensional metric which has no local bulk polarisations. Each KK-mode with $\,\vec{n} \neq 0\,$ corresponds to a massive three-dimensional
spin-two field with two local polarisations. The moduli values in (\ref{VEVs_8_moduli}) determine the normalised masses of the spin-2 KK-modes to be
\begin{equation}
\label{spin-2_masses_general}
\begin{aligned}
m^{2}_{\textrm{spin-}2} \, L^{2} & \,=\,   \sum_{A=1}^{7} \left( \frac{L_{3}}{\rho \, \ell_{A} } \right)^{2}  n_{A}^{2}  \\[2mm]
& \,=\, \dfrac{576x^2}{P(x)}
\Bigg[\dfrac{f_{41}f_{42}\,n_1^2+f_{43}f_{44}\,n_2^2}{P_1(x)}+\dfrac{f_{41}f_{43}\,n_3^2+f_{42}f_{44}\,n_4^2}{P_2(x)}+\dfrac{f_{41}f_{44}\,n_5^2+f_{42}f_{43}\,n_6^2}{P_3(x)} \\[4mm]
& \hspace{17mm} + \dfrac{|f_{6}|}{2}\,n_7^2
\Bigg] \ .
\end{aligned}
\end{equation}
Importantly, each contribution proportional to $\,n_A^2\,$ in the mass formula (\ref{spin-2_masses_general}) is multiplied by flux parameters which are not restricted by the tadpole cancellation conditions (\ref{Tadpole_O4/D4_123}). These are the fluxes that can be rescaled according to (\ref{scalings_N}) to obtain a parametrically controlled, scale-separated AdS$_3$ flux vacuum. Consequently, in the scale-separated limit $N \rightarrow \infty$, all spin-2 KK-modes with non-zero momentum vector $\vec{n}$ also decouple. From (\ref{spin-2_masses_general}), it also becomes clear that having $\,f_{6}\,$ unrestricted is essential for the decoupling of the spin-$2$ KK-modes with momentum along the $\,\textrm{S}^{1}\,$ circle with coordinate $\,y^{7}$.

Interestingly, an upper bound on the conformal dimension of the lightest massive spin-2 KK-mode, $\,\Delta_{\textrm{KK,min}}$, can be derived in terms of the holographic central charge $\,c$. The key observation is that the central charge in (\ref{central_charge_L3_L7_gs}) depends on the internal geometry only through its overall volume, whereas the mass of the lightest massive spin-2 KK-mode in (\ref{spin-2_masses_general}) is determined by the smallest of the seven ratios $\,\lambda_{A} \equiv L_3/(\rho\,\ell_A)$, which we will denote 
\begin{equation}
\lambda_{\textrm{min}} \equiv \min_A\left(\lambda_A\right) \ .
\end{equation}
From the mass formula (\ref{spin-2_masses_general}), one finds the upper bound
\begin{equation}
\label{lambda_min_bound}
\lambda_{\min}^{9} \le  (\lambda_1 \cdots \lambda_6) \, \lambda_7^3
    =\frac{(24x)^9}{P(x)^{\frac{11}{2}}}
    \left(\frac{|f_{41} f_{42} f_{43} f_{44} f_{6}|}{2}\right)^{\frac{3}{2}} \ ,
\end{equation}
where the equality holds if and only if all seven ratios $\,\lambda_A\,$ coincide. Using the central charge in (\ref{central_charge}), we can re-express (\ref{lambda_min_bound}) as
\begin{equation}
\lambda_{\min}^{2} \,\,\leq\,\, \frac{2^{\frac{11}{3}}\,3^{\frac{2}{3}}\,x}{P(x)^{\frac{5}{9}}}\,(G_3 \, c)^{\frac{1}{3}} \ .
\end{equation}
This translates into an upper bound for the mass of the lightest massive spin-2 KK-mode $\,m_{\textrm{KK,min}}^2 L^2=\lambda_{\textrm{min}}^2\,$ and then, using the mass-dimension relation for spin-2 fields in AdS$_3$, also into an upper bound for the spin-2 gap
\begin{equation}
\Delta_{\textrm{KK,min}} = 1+\sqrt{1+\lambda_{\textrm{min}}^2}  \leq 1+\sqrt{1+\frac{2^{\frac{11}{3}}3^{\frac{2}{3}}\,x}{P(x)^{\frac{5}{9}}}\,(G_3 \, c)^{\frac{1}{3}}} \ .
\end{equation}
Although the spin-2 gap is not uniquely determined by the central charge, its growth in the large central charge limit, at fixed tadpole-constrained fluxes, is thus bounded by
\begin{equation}
\Delta_{\textrm{KK,min}}\lesssim c^{\frac{1}{6}} \ .
\end{equation}
The above bound establishes an upper limit on the spin-2 gap within our family of AdS$_3$ flux vacua. At fixed holographic central charge and tadpole-constrained fluxes, the conformal dimension of the lightest massive spin-2 KK-mode is maximised by an exactly isotropic internal space -- whenever such a configuration is realised by the allowed fluxes -- as in the isotropic case discussed in the previous section. Any departure from isotropy thus prevents the saturation of the bound, establishing a direct connection between the shape of the internal geometry and the holographic spin-2 gap.

Finally, let us stress that the above result concerns only the spin-2 sector and does not, by itself, establish the decoupling of the full KK spectrum. Indeed, as discussed in \cite{Bachas:2011xa}, the universality of the spin-2 mass operator contrasts with the more intricate structure of the linearised equations governing lower-spin fluctuations, which generally depend not only on the background geometry but also on the background fluxes. Establishing parametric decoupling in these sectors requires a dedicated analysis that we leave for future work.

\section{The D2-D4-D6-NS5 intersection}
\label{sec:IIA}

In this section we identify the brane intersection underlying the massless type IIA supersymmetric flux vacua in the previous section.

\begin{table}[t]
\centering
\renewcommand{\arraystretch}{1.5}
\begin{tabular}{|c||cc||c||cc|cc|cc||c||c|}
\hline
 & $dt$ & $dx$ & $dR$ & $\eta^{1}$  & $\eta^{2}$ & $\eta^{3}$  & $\eta^{4}$ & $\eta^{5}$ & $\eta^{6}$ & $\eta^{7}$ & Flux \\ 
\hline
\hline
$\textrm{O}4$/$\textrm{D}4^{(1)}$ & $\times$ & $\times$ & & $\times$ & & $\times$ & & $\times$ & & & $f_{41}$ \\
\hline
\hline
$\textrm{O}4$/$\textrm{D}4^{(2)}$   & $\times$ & $\times$ &  &  $\times$ &   &  & $\times$ &  & $\times$ & & $f_{42}$ \\ 
$\textrm{O}4$/$\textrm{D}4^{(3)}$ & $\times$ & $\times$ &  &  & $\times$ & $\times$  &   &  & $\times$ &  & $f_{43}$ \\
$\textrm{O}4$/$\textrm{D}4^{(4)}$   & $\times$ & $\times$ &  &  & $\times$  &  & $\times$ & $\times$  &   & & $f_{44}$ \\
\hline
\hline
$\textrm{O}6$/$\textrm{D}6^{(1)}$ & $\times$ & $\times$ &  & & & $\times$ & $\times$ &  $\times$ & $\times$  & $\times$ & $f_{21}$ \\
$\textrm{O}6$/$\textrm{D}6^{(2)}$ & $\times$ & $\times$ & & $\times$ & $\times$ &  &   &  $\times$ & $\times$ & $\times$ & $f_{22}$\\ 
$\textrm{O}6$/$\textrm{D}6^{(3)}$ & $\times$ & $\times$ &  & $\times$  & $\times$ & $\times$ & $\times$ &  &  & $\times$ & $f_{23}$  \\
\hline
\hline
$\textrm{O}2$/$\textrm{D}2$ & $\times$ & $\times$ &  &  &  &  &   &  &  & $\times$ & $f_{6}$  \\
\hline
\hline
 $\textrm{NS}5^{(1)}$ & $\times$ & $\times$ &  &  &  &  $\times$ & $\times$ & $\times$  & $\times$  &  &  $h_{1}$ \\
 $\textrm{NS}5^{(2)}$ & $\times$ & $\times$ &  & $\times$ & $\times$&  &   & $\times$ & $\times$  &  & $h_{2}$  \\
 $\textrm{NS}5^{(3)}$ & $\times$ & $\times$ &  & $\times$ & $\times$ & $\times$ & $\times$ &  & &  &  $h_{3}$ \\
\hline
\end{tabular}
\caption{Type IIA domain-wall branes responsible for the fluxes supporting the AdS$_{3}$ flux vacua that emerge in the near-horizon region of the brane intersection.}
\label{tab:DW-branes_IIA}
\end{table}

\subsection{A first approach: the background solution}

As a first approach to the underlying type IIA brane intersection, let us flux backtrack the AdS$_{3}$ flux vacua following the method in \cite{Apers:2025pon}. To this end, we first set to zero the fluxes  which are unrestricted and do not enter the tadpole cancellation conditions in (\ref{Tadpole_O4/D4_123}), namely,
\begin{equation}
f_{41}=f_{42}=f_{43}=f_{44}=0 
\hspace{5mm} \textrm{ and }  \hspace{5mm} 
f_{6} = 0 \ .
\end{equation}
The resulting three-dimensional supergravity possesses a supersymmetric (flat-sliced) domain-wall solution 
\begin{equation}
\label{DW_ansatz_IIA}
ds_{3}^{2} = dy^{2} + e^{2 A(y)} \, ds_{2}^{2} 
\hspace{10mm} \textrm{ with } \hspace{10mm}
e^{2A(y)} = y^{\frac{6}{5}} \ ,
\end{equation}
where $ds_{2}^2$ is the Mink$_{2}$ line element, and running scalars of the form
\begin{equation}
\label{DW_scalars_IIA}
\tau(y) \sim y^{\frac{3}{4}}
\hspace{6mm} , \hspace{6mm} 
\rho(y) \sim y^{\frac{9}{140}}
\hspace{6mm} , \hspace{6mm} 
\ell_{a}(y) \sim y^{-\frac{1}{70}}
\hspace{6mm} , \hspace{6mm} 
\ell_{i}(y) \sim y^{-\frac{1}{70}} \ .
\end{equation}
Its uplift to type IIA ten-dimensional supergravity reads
\begin{equation}
\label{background_solution_IIA}
\begin{array}{rcl}
ds_{10}^2 & \sim &  \hat{y}^{-\frac{6}{5}} \, ds_{2}^2 +  d\hat{y}^2 
+  \hat{y}^{\frac{2}{5}} \left[ \left(\eta^{a}\right)^{2}
+ \left(\eta^{i}\right)^{2} \right]  + \hat{y}^{\frac{6}{5}} \,  \left(\eta^{7}\right)^{2}   \ , \\[2mm]
g_{s}^{2} 
\,\,\,=\,\,\, e^{2\Phi} 
& \sim & \hat{y}^{-\frac{6}{5}} \ ,
\end{array}
\end{equation}
with $\hat{y} \sim y^{\frac{1}{4}}$, together with background fluxes
\begin{equation}
\label{background_solution_IIA_fluxes}
F_{(2)} = f_{21} \, \eta^{12} + f_{22} \, \eta^{34} + f_{23} \, \eta^{56}
\qquad , \qquad
H_{(3)} =  h_{1}  \, \eta^{127} +  h_{2}  \, \eta^{347}  +  h_{3}  \, \eta^{567}  \ .
\end{equation}
Note that the string coupling $\,g_{s}^{2}\,$ diverges at $\,\hat{y}=0\,$ indicating a strongly-coupled singularity. The same occurs for the ten-dimensional metric since the corresponding Ricci scalar goes like $\textrm{Ricci} \sim \hat{y}^{-2}$.

Following \cite{Apers:2026lgi}, the solution in~\eqref{background_solution_IIA}-\eqref{background_solution_IIA_fluxes} can be thought of as a \textit{background solution} generated by the $\mathrm{D}6^{(1,2,3)}$-branes and $\mathrm{NS}5^{(1,2,3)}$-branes in Table~\ref{tab:DW-branes_IIA}. It satisfies the equations of motion of massless type IIA supergravity in the presence of such sources, as given in Appendix~\ref{app:10D_EOMs_IIA}.  One can then incorporate the $\mathrm{D}4^{(1,2,3,4)}$ and $\mathrm{D}2$ branes in Table~\ref{tab:DW-branes_IIA} as probes by dressing the background solution with a set of appropriate $H$-functions (see  \eqref{H4-functions_color}-\eqref{H2-functions_color} below). The $\mathrm{D}4^{(1,2,3,4)}$-branes give rise to the unrestricted flux parameters $(f_{41},f_{42},f_{43},f_{44})$, while the $\mathrm{D}2$-branes give rise to the remaining unrestricted flux parameter $f_{6}$.

\subsection{Full brane intersection}
\label{sec:brane_intersection_IIA}

Using the harmonic superposition principle \cite{Tseytlin:1996bh}, we now describe the complete codimension-one D$2$-D$4$-D$6$-NS$5$ intersection whose near-horizon region reproduces the $\,\mathrm{AdS}_3\times\mathcal{M}_7\,$ supersymmetric flux vacua in Section~\ref{sec:SUSY_vacua}. The intersection is displayed in Table~\ref{tab:DW-branes_IIA}, and the  corresponding ten-dimensional metric is of the form
\begin{equation}
\label{10D_domain_wall}
\begin{array}{rcl}
ds_{10}^2 & = &  \left(H_2 \, H_{4}^{(1)} \, H_{4}^{(2)} \, H_{4}^{(3)} \, H_{4}^{(4)} \right)^{-\frac{1}{2}}\left(H_{6}^{(1)} \, H_{6}^{(2)} \, H_{6}^{(3)} \right)^{-\frac{1}{2}} \, ds_{2}^2 \\[6mm]
&+& \left(H_2 \, H_{4}^{(1)} \, H_{4}^{(2)} \, H_{4}^{(3)}  \, H_{4}^{(4)} \right)^{\frac{1}{2}}\left(H_{6}^{(1)} \, H_{6}^{(2)} \, H_{6}^{(3)} \right)^{\frac{1}{2}} \, \left(\displaystyle\prod_{i=1,2,3} H_{\textrm{NS}}^{(i)}\right)  \,  dR^2 
\\[6mm]
&+& \left(\dfrac{H_2 \, H_{6}^{(1)}}{H_{6}^{(2)}\,H_{6}^{(3)}}\right)^{\frac{1}{2}}\,H_{\textrm{NS}}^{(1)}
\,
\left[ \left(\dfrac{H_{4}^{(3)}\, H_{4}^{(4)}}{H_{4}^{(1)} \, H_{4}^{(2)}}\right)^{\frac{1}{2}}
\, \left(\eta^{1}\right)^{2} 
+
\left(\dfrac{H_{4}^{(1)}\, H_{4}^{(2)}}{H_{4}^{(3)}\,H_{4}^{(4)}}\right)^{\frac{1}{2}}
\, \left(\eta^{2}\right)^{2} \right] \\[6mm]
&+& \left(\dfrac{H_2 \, H_{6}^{(2)}}{H_{6}^{(1)}\,H_{6}^{(3)}}\right)^{\frac{1}{2}}\,H_{\textrm{NS}}^{(2)}
\,
\left[
\left(\dfrac{H_{4}^{(2)}\, H_{4}^{(4)}}{H_{4}^{(1)} \, H_{4}^{(3)}}\right)^{\frac{1}{2}}
\, \left(\eta^{3}\right)^{2}
+ \left(\dfrac{H_{4}^{(1)} \, H_{4}^{(3)}}{H_{4}^{(2)}\,H_{4}^{(4)}}\right)^{\frac{1}{2}}
\, \left(\eta^{4}\right)^{2} \right] \\[6mm]
&+& \left(\dfrac{H_2 \,H_{6}^{(3)}}{H_{6}^{(1)}\,H_{6}^{(2)}}\right)^{\frac{1}{2}}\, H_{\textrm{NS}}^{(3)}
\,
\left[  \left(\dfrac{H_{4}^{(2)}\, H_{4}^{(3)}}{H_{4}^{(1)}\, H_{4}^{(4)}}\right)^{\frac{1}{2}}
\, \left(\eta^{5}\right)^{2}  
+
\left(\dfrac{H_{4}^{(1)}\,H_{4}^{(4)}}{H_{4}^{(2)}\,H_{4}^{(3)}}\right)^{\frac{1}{2}}
\,\left(\eta^{6}\right)^{2} \right] \\[6mm]
&+&  \left(\dfrac{ H_{4}^{(1)} \, H_{4}^{(2)} \, H_{4}^{(3)}\, H_{4}^{(4)}}{H_2} \right)^{\frac{1}{2}}\left(H_{6}^{(1)} \, H_{6}^{(2)} \, H_{6}^{(3)} \right)^{-\frac{1}{2}}  \,  \left(\displaystyle\prod_{i=1,2,3} H_{\textrm{NS}}^{(i)}\right) \, \left(\eta^{7}\right)^{2} \ ,
\end{array}
\end{equation}
where $ds_{2}^2$ is the Mink$_{2}$ line element, and the $H$-functions only depend on the coordinate $R$, which is transverse to all the domain-wall branes in Table~\ref{tab:DW-branes_IIA}. The ten-dimensional dilaton is given by
\begin{equation}
    \label{10D_dilaton}
    e^{2\Phi} \quad = \quad \left(\displaystyle\prod_{i=1,2,3} H_{\textrm{NS}}^{(i)}\right)\,\left(\dfrac{H_{2}}{H_{4}^{(1)}\,H_{4}^{(2)}\,H_{4}^{(3)}\,H_{4}^{(4)}}\right)^{\frac{1}{2}}\,\left(H_{6}^{(1)}\,H_{6}^{(2)}\,H_{6}^{(3)}\right)^{-\frac{3}{2}}\, .
\end{equation}
The type IIA field strengths are given by
\begin{equation}
    \label{Domain_wall_fluxes}
    \begin{array}{rcl}
    H_{(3)} &=& -\dfrac{\left(H_{\textrm{NS}}^{(1)}\right)'}{H_{6}^{(2)}\,H_{6}^{(3)}}  \, \eta^{127} -\dfrac{\left(H_{\textrm{NS}}^{(2)}\right)'}{H_{6}^{(1)}\,H_{6}^{(3)}}   \, \eta^{347}  -\dfrac{\left(H_{\textrm{NS}}^{(3)}\right)'}{H_{6}^{(1)}\,H_{6}^{(2)}}   \, \eta^{567}  \ ,\\[8mm]
    F_{(2)} &=& -\dfrac{\left(H_{6}^{(1)}\right)'}{H_{\textrm{NS}}^{(2)}\,H_{\textrm{NS}}^{(3)}} \, \eta^{12} - \dfrac{\left(H_{6}^{(2)}\right)'}{H_{\textrm{NS}}^{(3)}\,H_{\textrm{NS}}^{(1)}} \, \eta^{34} - \dfrac{\left(H_{6}^{(3)}\right)'}{H_{\textrm{NS}}^{(1)}\,H_{\textrm{NS}}^{(2)}} \, \eta^{56} \ , 
\end{array}
\end{equation}
together with
\begin{equation}
F_{(4)} \quad = \quad F_{(4)}^{(ele)} \, + \, F_{(4)}^{(mag)} \ ,
\end{equation}
where
\begin{equation}
    \label{Domain_wall_fluxes_F4}
    \begin{array}{rcl}
    F_{(4)}^{(ele)} &=& d\left(H_{2}^{-1}\right)\wedge dt \wedge dx \wedge \eta^7 \ , \\[4mm]
    F_{(4)}^{(mag)} &=&  -\left(H_{4}^{(1)}\right)' \, \eta^{2467}  + \left(H_{4}^{(2)}\right)' \, \eta^{2357}  + \left(H_{4}^{(3)}\right)' \, \eta^{4517}  + \left(H_{4}^{(4)}\right)' \, \eta^{6137} \ .
\end{array}
\end{equation}
The brane intersection (\ref{10D_domain_wall})--(\ref{Domain_wall_fluxes_F4}) solves the massless type IIA equations of motion given in Appendix~\ref{app:10D_EOMs_IIA}, including both background and domain-wall sources, for arbitrary choices of the $H$-functions. Moreover, it specifies a class of supersymmetric $\,\mathbb{R}^{1,1}\times\mathcal{M}_8\,$ warped backgrounds of type IIA supergravity of the type investigated in \cite{Macpherson:2024qfi}.

\subsection{AdS$_{3}$ and asymptotic regions}
\label{sec:AdS&Asymp_limits_IIA}

The fluxes $(f_{41},f_{42}, f_{43}, f_{44})$ and $f_{6}$ do not appear in the tadpole cancellation conditions (\ref{Tadpole_O4/D4_123}). The $H$-functions for the corresponding domain-wall branes in Table \ref{tab:DW-branes_IIA}, \textit{i.\,e.} D4$^{(1,2,3,4)}$- and D$2$-branes, are taken harmonic in the unique overall transverse coordinate $\,R$. This is
\begin{equation}
\label{H4-functions_color}
H_{4}^{(1)} = 1 - f_{41} \, R 
\hspace{4mm} , \hspace{4mm}
H_{4}^{(2)} = 1 - f_{42} \, R
\hspace{4mm} , \hspace{4mm}
H_{4}^{(3)} = 1 - f_{43} \, R
\hspace{4mm} , \hspace{4mm}
H_{4}^{(4)} = 1 - f_{44} \, R \ ,
\end{equation}
and
\begin{equation}
\label{H2-functions_color}
H_{2} = 1 - f_{6} \, R \ .
\end{equation}
A simple \textit{choice} of $H$-functions for the domain-wall D$6^{(1,2,3)}$-branes and NS$5^{(1,2,3)}$-branes in Table~\ref{tab:DW-branes_IIA} associated with the fluxes entering the tadpole cancellation conditions in (\ref{Tadpole_O4/D4_123}) is
\begin{equation}
\label{H6_123_choice}
\begin{array}{rcl}
H_{6}^{(1)} &=& -\dfrac{c_2 \, c_3}{a_1} R^{a_1-1} \big( 1 + f_{21} R \big) \ , \\[4mm]
H_{6}^{(2)} &=& - \dfrac{c_1 \, c_3}{a_2} R^{a_2-1} \big( 1 + f_{22} R \big) \ , \\[4mm] 
H_{6}^{(3)} &=& -\dfrac{c_1 \, c_2}{a_3} R^{a_3-1} \big( 1 + f_{23} R \big) \ ,
\end{array}
\end{equation}
together with
\begin{equation}
\label{HNS_123_choice}
H_{\textrm{NS}}^{(1)} =  c_1 \, R^{b_1-1} \big( 1 + R \big) 
\hspace{4mm} , \hspace{4mm}
H_{\textrm{NS}}^{(2)} =  c_2 \,  R^{b_2-1} \big( 1 + R \big) 
\hspace{4mm} , \hspace{4mm}
H_{\textrm{NS}}^{(3)} = c_3 \, R^{b_3-1} \big( 1 + R \big)  \ .
\end{equation}
The constants $a_{i}$, $b_{i}$ and $c_{i}$, with $i=1,2,3$, will be fixed by demanding that the brane intersection recovers the $\,\textrm{AdS}_{3} \times \mathcal{M}_{7}\,$ flux vacua of Section~\ref{sec:SUSY_vacua} in the near-horizon region. Note that the coordinate $\,R\,$ relates to the coordinate $\hat{y}$ in (\ref{background_solution_IIA}) as $\,R \sim \hat{y}^{-\frac{4}{5}}$. This means that the near-horizon region, where the effect of the branes becomes strong, corresponds to the limit $R\rightarrow \infty$, whereas the asymptotic region corresponds to $\,R\to0$.

\subsubsection*{Recovering the $\,\textrm{AdS}_{3} \times \mathcal{M}_{7}\,$ flux vacuum in the near-horizon limit}

In the near-horizon region, $\,R \rightarrow \infty$, the $H$-functions for the D$4^{(1,2,3,4)}$-branes in (\ref{H4-functions_color}) approach
\begin{equation}
\label{H4_1234_scalings_horizon}
H_{4}^{(1)} \big|_{\infty}  \sim  - f_{41} \, R 
\hspace{3mm} , \hspace{3mm}
H_{4}^{(2)} \big|_{\infty}  \sim  - f_{42} \, R
\hspace{3mm} , \hspace{3mm}
H_{4}^{(3)} \big|_{\infty}  \sim  - f_{43} \, R
\hspace{3mm} , \hspace{3mm}
H_{4}^{(4)} \big|_{\infty}  \sim  - f_{44} \,  R \ ,
\end{equation}
whereas the one for the D$2$-brane in (\ref{H2-functions_color}) approaches
\begin{equation}
\label{H2_scalings_horizon}
H_{2} \big|_{\infty}  \sim  - f_{6} \,  R \ .
\end{equation}
Similarly, the $H$-functions encoding the D$6^{(1,2,3)}$-branes in (\ref{H6_123_choice}) approach
\begin{equation}
\label{H6_123_scalings_horizon}
H_{6}^{(1)} \big|_{\infty}  \sim  - \dfrac{c_2 c_3}{a_1} f_{21} \, R^{a_1} 
\hspace{4mm} , \hspace{4mm}
H_{6}^{(2)} \big|_{\infty}  \sim  - \dfrac{c_1 c_3}{a_2} f_{22} \, R^{a_2} 
\hspace{4mm} , \hspace{4mm}
H_{6}^{(3)} \big|_{\infty}  \sim  - \dfrac{c_1 c_2}{a_3} f_{23} \, R^{a_3} ,
\end{equation}
while the ones for the NS$5^{(1,2,3)}$-branes in (\ref{HNS_123_choice}) approach
\begin{equation}
\label{HNS_123_scalings_horizon}
H_{\textrm{NS}}^{(1)} \big|_{\infty}  \sim  c_1 \, R^{b_1} 
\hspace{4mm} , \hspace{4mm}
H_{\textrm{NS}}^{(2)} \big|_{\infty}  \sim  c_2 \, R^{b_2}
\hspace{4mm} , \hspace{4mm}
H_{\textrm{NS}}^{(3)} \big|_{\infty}  \sim  c_3 \, R^{b_3} \ .
\end{equation}
Then, the $\,\textrm{AdS}_{3} \times \mathcal{M}_{7}\,$ flux vacua of Section~\ref{sec:SUSY_vacua} are recovered in the near-horizon region of the brane intersection if the $a_{i}$, $b_{i}$ and $c_{i}$ constants entering the $H$-functions are set to
\begin{equation}
\label{a&b_exponents_near_horizon}
\begin{array}{lclclc}
a_1 = - 2 \dfrac{f_{21}}{P_1(x)}  & , &  a_2 = - 2 \dfrac{f_{22}}{P_2(x)} & , &  a_3 = - 2 \dfrac{f_{23}}{P_3(x)} & , \\[4mm]
b_1 = -2 + 2 \dfrac{f_{21}}{P_1(x)} & , &  b_2 = -2 + 2 \dfrac{f_{22}}{P_2(x)} & , &  b_3 = -2 + 2 \dfrac{f_{23}}{P_3(x)}  & ,
\end{array}
\end{equation}
and
\begin{equation}
\label{c_exponents_near_horizon}
c_1 \, c_2 \, c_3 = \frac{24 \, x}{P(x)} \ .
\end{equation}
From (\ref{a&b_exponents_near_horizon}) and (\ref{P1P2P3}), it then follows that $\,-2 < a_{i},b_{i}<0$. Moreover, combining (\ref{a&b_exponents_near_horizon}) with the constraint (\ref{rational_equation}), one can derive the three identities
\begin{equation}
\label{scaling_exponents_sum}
\sum_{i=1}^{3} a_i = -3
\hspace{8mm} , \hspace{8mm}
\sum_{i=1}^{3} b_i = -3
\hspace{8mm} \textrm{and} \hspace{8mm}
a_i + b_i = -2 \quad \textrm{(no sum over $i$)} \, ,
\end{equation}
which simplify the evaluation of the near-horizon limit of the ten-dimensional metric (\ref{10D_domain_wall}) and dilaton (\ref{10D_dilaton}).

\subsubsection*{The asymptotic region}

For our choice of $H$-functions in (\ref{H4-functions_color})-(\ref{HNS_123_choice}) with exponents given in (\ref{a&b_exponents_near_horizon}), the asymptotic spacetime becomes (locally) Riemann-flat in the orthonormal frame at $R \rightarrow 0$. In this limit, the $H$-functions in (\ref{H4-functions_color})-(\ref{H2-functions_color}) read
\begin{equation}
\label{colour_H_asymptotics}
H_{4}^{(1)}\big|_{0} \sim 1
\hspace{5mm} , \hspace{5mm}
H_{4}^{(2)}\big|_{0} \sim 1 
\hspace{5mm} , \hspace{5mm}
H_{4}^{(3)}\big|_{0} \sim 1
\hspace{5mm} , \hspace{5mm}
H_{4}^{(4)}\big|_{0} \sim 1 
\hspace{5mm} , \hspace{5mm}
H_{2}\big|_{0} \sim 1 \ ,
\end{equation}
whereas the ones in (\ref{H6_123_choice}) and (\ref{HNS_123_choice}) respectively scale as
\begin{equation}
\label{H6_123_asymptotics}
H_{6}^{(1)} \sim \, R^{a_1-1}
\hspace{5mm} , \hspace{5mm}
H_{6}^{(2)} \sim \,  R^{a_2-1}  
\hspace{5mm} , \hspace{5mm}
H_{6}^{(3)} \sim \, R^{a_3-1}  \ ,
\end{equation}
\begin{equation}
\label{H5_123_asymptotics}
H_{\textrm{NS}}^{(1)} \sim \, R^{b_1-1}
\hspace{5mm} , \hspace{5mm}
H_{\textrm{NS}}^{(2)} \sim \,  R^{b_2-1}  
\hspace{5mm} , \hspace{5mm}
H_{\textrm{NS}}^{(3)} \sim \, R^{b_3-1}  \ .
\end{equation}
The non-vanishing components of the Riemann tensor in the orthonormal frame of a static observer behave as $\,R^{7}\,$ and hence vanish in the asymptotic limit $\,R\to 0$, irrespective of the choice of fluxes. Following \cite{Morris:1988cz}, we have also verified that, despite the divergent Lorentz factor $\,\gamma\sim R^{-3/2}\,$, the Riemann tensor components in the orthonormal frame of a radially freely falling observer decay at least as $\,R^{4}\,$. The asymptotic region is thus free of tidal forces for
such observers and lies at infinite proper time. Moreover, the string coupling vanishes asymptotically as $\,g_{s}^{2} = e^{2\Phi}\sim R^3$, while the internal radii grow as $\,R^{-1/2}\,$ along the first six internal directions and as $\,R^{-3/2}\,$ along the distinguished $\textrm{S}^1$. Thus, the asymptotic region is both weakly coupled and locally Riemann-flat, with all internal directions becoming decompactified.

\section{From massless IIA to M-theory}
\label{sec:11D}

In this section we first present the uplift of the supersymmetric AdS$_{3}$ flux vacua of Section~\ref{sec:SUSY_vacua} to eleven-dimensional supergravity -- the low energy limit of M-theory -- and then construct a brane intersection that recovers such vacua in the near-horizon limit.

\subsection{The M-theory flux compactification}

The embedding of massless IIA supergravity into 11D supergravity works as follows. The 11D metric is expressed in terms of the type IIA fields as
\begin{equation}
\label{11D_metric_from_IIA}
ds_{11}^{2} = e^{-\frac{2}{3}\Phi} ds_{10}^{2} + e^{\frac{4}{3}\Phi} \left(\eta^{8}\right)^{2} \ ,
\end{equation}
where we have introduced the one-form
\begin{equation}
\label{eta_8_def}
\eta^{8} = dy^{8} + C_{(1)}
\qquad \textrm{ with } \qquad
F_{(2)} = dC_{(1)} \ .
\end{equation}
The 11D four-form flux, $G_{(4)}$, is expressed in terms of the type IIA ones as
\begin{equation}
\label{G4_flux_from_IIA}
G_{(4)} = F_{(4)} + H_{(3)} \wedge \eta^{8} \ ,
\end{equation}
so that, provided $dH_{3}=0$ and in the presence of the $\widetilde{\textrm{OM}5}$/$\widetilde{\textrm{M}5}$ sources, one has that
\begin{equation}
\label{dG4_flux_from_IIA}
dG_{(4)} \neq 0 \quad \Rightarrow \quad dF_{(4)} - H_{(3)} \wedge F_{(2)} \neq 0 \ ,
\end{equation}
in agreement with (\ref{Tadpole_O4/D4_123}). The uplift of the supersymmetric AdS$_{3}$ flux vacua of Section~\ref{sec:SUSY_vacua} to eleven-dimensional supergravity gives rise to $\,\textrm{AdS}_{3} \times \mathcal{M}_{8}\,$ solutions supported by background gauge and metric fluxes and spacetime-filling sources. The latter are summarised in Table~\ref{tab:sources_M-theory} and are in one-to-one correspondence with their type IIA counterparts listed in Table~\ref{tab:sources_IIA}.

\begin{table}[t]
\centering
\renewcommand{\arraystretch}{1.5}
\begin{tabular}{|c||cc||c||cc|cc|cc||c|c|}
\hline
 & $dt$ & $dx$ & $dR$ & $\eta^{1}$  & $\eta^{2}$ & $\eta^{3}$  & $\eta^{4}$ & $\eta^{5}$ & $\eta^{6}$ & $\eta^{7}$  & $\eta^{8}$  \\
\hline
\hline
$\widetilde{\textrm{OKK}6}$/$\widetilde{\textrm{KK}6}^{(1)}$   & $\times$ & $\times$ & $\times$  &   & $\times$  & $\times$ &  & $\times$ &  & $\times$ & $\bullet$ \\ 
$\widetilde{\textrm{OKK}6}$/$\widetilde{\textrm{KK}6}^{(2)}$    & $\times$ & $\times$ & $\times$  & $\times$  &  &  & $\times$   & $\times$ &  & $\times$ & $\bullet$ \\
$\widetilde{\textrm{OKK}6}$/$\widetilde{\textrm{KK}6}^{(3)}$   & $\times$ & $\times$ &  $\times$ &  $\times$ &   & $\times$ &  &   & $\times$  & $\times$ & $\bullet$ \\ 
\hline
\hline
$\widetilde{\textrm{OM}5}$/$\widetilde{\textrm{M}5}^{(1)}$ & $\times$ & $\times$ & $\times$ &  $\times$ & $\times$  & &  &  &  &  & $\times$  \\ 
$\widetilde{\textrm{OM}5}$/$\widetilde{\textrm{M}5}^{(2)}$ & $\times$ & $\times$ & $\times$ &  &  & $\times$  & $\times$  &  &  &   & $\times$ \\
$\widetilde{\textrm{OM}5}$/$\widetilde{\textrm{M}5}^{(3)}$ & $\times$ & $\times$ & $\times$ &  &  &  &  & $\times$ & $\times$  & & $\times$  \\
\hline
\hline
$\widetilde{\textrm{OM}9}$/$\widetilde{\textrm{M}9}$ & $\times$ & $\times$ & $\times$  &  $\times$ & $\times$ & $\times$  & $\times$  & $\times$  & $\times$ &  & $\times$  \\
\hline
\end{tabular}
\caption{M-theory spacetime-filling brane and KK6-monopole sources behind the AdS$_{3}$ flux vacua. Only the $\,\widetilde{\textrm{OM}5}$/$\widetilde{\textrm{M}5}^{(1,2,3)}\,$ sources enter the non-zero tadpole cancellation conditions (\ref{dG4_flux_from_IIA}). We refer to \cite{Bergshoeff:1998bs} for a discussion of the conjectured M9-branes.}
\label{tab:sources_M-theory}
\end{table}

\subsubsection{The internal space: a twisted eight-torus geometry}

From (\ref{11D_metric_from_IIA}) and (\ref{eta_8_def}), the components of the type IIA flux $F_{(2)}$ are understood as M-theory metric fluxes of the form $\omega_{ai}{}^{8}$ in the eight-dimensional internal space associated with KK6-monopoles in M-theory. More concretely, we have to consider an extended basis of one-forms $\left\lbrace \eta^{A},\eta^{8}\right\rbrace$ obeying the Maurer--Cartan equations
\begin{equation}
\label{deta_M-theory}
d\eta^{A} = 0
\qquad , \qquad
d\eta^{8} = F_{(2)} = f_{21} \, \eta^{1} \wedge \eta^{2} + f_{22} \, \eta^{3} \wedge \eta^{4} + f_{23} \, \eta^{5} \wedge \eta^{6} \ ,
\end{equation}
with \textit{constant} metric fluxes $\,(f_{21},f_{22},f_{23})$, so now the internal space becomes a twisted eight-torus $\,\textrm{T}_{\omega}^{8}$ \cite{Hull:2005hk,Hull:2006tp}. In particular, it is an eight-dimensional two-step nilmanifold with non-positive scalar curvature. The Maurer--Cartan equations (\ref{deta_M-theory}) can be integrated to (up to gauge fixing)
\begin{equation}
\eta^{A} = dy^{A}
\,\,\,\,\,\,\, \textrm{and} \,\,\,\,\,\,\,
\eta^{8} = dy^{8} + C_{(1)}
\quad \textrm{ with } \quad
C_{(1)} = f_{21} \, y^{1} \, dy^{2} + f_{22} \, y^{3} \, dy^{4} + f_{23} \, y^{5} \, dy^{6} \ , 
\end{equation}
so that $\,F_{(2)} = dC_{(1)}\,$ recovers the type IIA flux background in (\ref{IIA_fluxes_F}).

\subsubsection{On scale separation in M-theory}

Using (\ref{11D_metric_from_IIA}) and (\ref{10D_metric})-(\ref{ds7_metric}), the eleven-dimensional metric can be written as
\begin{equation}
\label{11D_metric_scales}
ds_{11}^{2} =  \tilde{\tau}^{-2} \, ds_3^{2} + \tilde{\rho}^{2}
\left[ \, \sum_{A=1}^{7} \tilde{\ell}_A^{\,2} \, (\eta^{A})^{2} + 
\tilde{\ell}_{8}^{\,2} \, (\eta^{8})^{2}
\right] \ , 
\end{equation}
where the one-form basis $\left\lbrace \eta^{A},\eta^{8} \right\rbrace$ obeys (\ref{deta_M-theory}), and where we have introduced the M-theory moduli
\begin{equation}
\label{M-theory_moduli}
\tilde{\tau} =
\tilde{\rho}^{\,8} = \left( \rho^{7} \, \tau^{5}\right)^{\frac{1}{6}}
\quad , \quad 
\tilde{\ell}_{A} = \left(\dfrac{\tau}{\rho^{5}}\right)^{\frac{1}{16}} \, \ell_{A} \hspace{5mm} (A=1,\ldots,7)
\quad ,\quad
\tilde{\ell}_{8} =  \left(\dfrac{\rho^{5}}{\tau}\right)^{\frac{7}{16}} \ .
\end{equation}
The eight-dimensional metric between brackets has unit volume by virtue of $\,\tilde{\ell}_{8}=(\tilde{\ell}_{1} \cdots \tilde{\ell}_{7})^{-1}$.

Bringing the type IIA discussion of scale separation in Section~\ref{sec:scale_separation_IIA} to the M-theory context using the M-theory moduli in (\ref{M-theory_moduli}), it is straightforward to show that
\begin{equation}
\frac{L_3}{L_8} = \frac{\tilde{\tau}^{-1} L}{\tilde{\rho}}\sim N^{\frac{\alpha}{4} + \frac{\beta}{16}} \ .
\end{equation}
Then, any choice of positive exponents will lead to $L_{3} \gg L_{8} \gg 1$ in the limit $N \gg 1$. However, it also follows that 
\begin{eqnarray}
\label{gs_L8_relation}
g_{s}^{\frac{2}{3}} = \tilde{\rho} \, \tilde{\ell}_{8} \sim (\tilde{\rho} \, \tilde{\ell}_{7})^{-\frac{1}{2}} \sim N^{-\frac{1}{6}(\alpha - \beta)} \ .
\end{eqnarray}
Consequently, accessing the strongly coupled type IIA regime, $g_s \gg 1$, in which an eleven-dimensional M-theory description would naturally become appropriate, necessarily comes at the expense of shrinking the internal cycle of radius $\,\tilde{\rho}\,\tilde{\ell}_7$. This obstructs the existence of a parametrically controlled eleven-dimensional supergravity regime. The controlled supergravity description of these flux vacua is therefore intrinsically ten-dimensional. Nevertheless, for completeness and to gain further insight into their higher-dimensional origin, we construct the corresponding eleven-dimensional brane intersection.

\subsection{The M2-M5-KK6 intersection}
\label{sec:brane_intersection_11D}

In this section we identify the domain-wall branes underlying the scale-separated AdS$_{3}$ flux vacua in the M-theory picture. These branes form the codimension-one M2-M5-KK6 intersection displayed in Table~\ref{tab:DW-branes_M-theory} and are in one-to-one correspondence with their type IIA counterparts listed in Table~\ref{tab:DW-branes_IIA}.

\begin{table}[t]
\centering
\renewcommand{\arraystretch}{1.5}
\begin{tabular}{|c||cc||c||cc|cc|cc||c||c||c|}
\hline
 & $dt$ & $dx$ & $dR$ & $\eta^{1}$  & $\eta^{2}$ & $\eta^{3}$  & $\eta^{4}$ & $\eta^{5}$ & $\eta^{6}$ & $\eta^{7}$ & $\eta^{8}$ & Flux \\ 
\hline
\hline
$\textrm{OM}5$/$\textrm{M}5^{(4)}$ & $\times$ & $\times$ & & $\times$ & & $\times$ & & $\times$ & & & $\times$ &  $f_{41}$ \\
\hline
\hline
$\textrm{OM}5$/$\textrm{M}5^{(5)}$   & $\times$ & $\times$ &  &  $\times$ &   &  & $\times$ &  & $\times$ & & $\times$ & $f_{42}$ \\ 
$\textrm{OM}5$/$\textrm{M}5^{(6)}$ & $\times$ & $\times$ &  &  & $\times$ & $\times$  &   &  & $\times$ &  & $\times$ & $f_{43}$ \\
$\textrm{OM}5$/$\textrm{M}5^{(7)}$   & $\times$ & $\times$ &  &  & $\times$  &  & $\times$ & $\times$  &   & & $\times$ & $f_{44}$ \\
\hline
\hline
$\textrm{OKK}6$/$\textrm{KK}6^{(1)}$ & $\times$ & $\times$ &  & & & $\times$ & $\times$ &  $\times$ & $\times$  & $\times$ & $\bullet$ & $f_{21}$ \\
$\textrm{OKK}6$/$\textrm{KK}6^{(2)}$ & $\times$ & $\times$ & & $\times$ & $\times$ &  &   &  $\times$ & $\times$ & $\times$ & $\bullet$ & $f_{22}$\\ 
$\textrm{OKK}6$/$\textrm{KK}6^{(3)}$ & $\times$ & $\times$ &  & $\times$  & $\times$ & $\times$ & $\times$ &  &  & $\times$ & $\bullet$ & $f_{23}$  \\
\hline
\hline
$\textrm{OM}2$/$\textrm{M}2$ & $\times$ & $\times$ &  &  &  &  &   &  &  & $\times$ & & $f_{6}$  \\
\hline
\hline
 $\textrm{OM}5$/$\textrm{M}5^{(1)}$ & $\times$ & $\times$ &  &  &  &  $\times$ & $\times$ & $\times$  & $\times$  &  &  & $h_{1}$ \\
 $\textrm{OM}5$/$\textrm{M}5^{(2)}$ & $\times$ & $\times$ &  & $\times$ & $\times$&  &   & $\times$ & $\times$  &  & & $h_{2}$  \\
 $\textrm{OM}5$/$\textrm{M}5^{(3)}$ & $\times$ & $\times$ &  & $\times$ & $\times$ & $\times$ & $\times$ &  & &  &  & $h_{3}$ \\
\hline
\end{tabular}
\caption{M-theory domain-wall branes and KK6-monopoles responsible for the fluxes supporting the AdS$_{3}$ flux vacua that emerge in the near-horizon region of the brane intersection.}
\label{tab:DW-branes_M-theory}
\end{table}

\subsubsection{A first approach: the background solution}

When expressed in terms of the M-theory moduli (\ref{M-theory_moduli}), the supersymmetric three-dimensional (flat-sliced) domain-wall solution in (\ref{DW_ansatz_IIA})-(\ref{DW_scalars_IIA}) takes the form
\begin{equation}
\tilde{\tau}(y) \sim \tilde{\rho}(y)^{8} \sim y^{\frac{7}{10}}
\hspace{6mm} , \hspace{6mm} 
\tilde{\ell}_{a}(y) \sim y^{\frac{1}{80}}
\hspace{6mm} , \hspace{6mm} 
\tilde{\ell}_{i}(y) \sim y^{\frac{1}{80}} 
\hspace{6mm} , \hspace{6mm} 
\tilde{\ell}_{7}(y) \sim y^{\frac{9}{80}} \ .
\end{equation}
Its uplift to eleven-dimensional supergravity reads
\begin{equation}
\label{background_solution_M}
ds_{11}^2 \sim \hat{y}^{-\frac{2}{3}} \, ds_{2}^{2}   
+   d\hat{y}^{2} 
+  \hat{y}^{\frac{2}{3}} \left[ (\eta^{a})^{2} + (\eta^{i})^{2} \right] 
+  \hat{y}^{\frac{4}{3}} (\eta^{7})^{2}
+  \hat{y}^{-\frac{2}{3}} (\eta^{8})^{2}
 \ , 
\end{equation}
with $\hat{y} \sim y^{\frac{3}{10}}$. The above 11D metric satisfies the 11D equations of motion with a background gauge flux of the form
\begin{equation}
\label{background_solution_M_fluxes}
G_{(4)} =  h_{1}  \, \eta^{1278} +  h_{2}  \, \eta^{3478}  +  h_{3}  \, \eta^{5678}  \ .
\end{equation}
The Ricci scalar associated with the 11D metric diverges at $\,\hat{y}=0$ since $\textrm{Ricci} \sim \hat{y}^{-2}$. The above background solution is generated by the $\textrm{OKK}6$/$\textrm{KK}6^{(1,2,3)}$ and $\textrm{OM}5$/$\textrm{M}5^{(1,2,3)}$ branes in Table~\ref{tab:DW-branes_M-theory}. This is the background solution being probed now by the unrestricted $\textrm{OM}5$/$\textrm{M}5^{(4,5,6,7)}$ and the $\textrm{OM}2$/$\textrm{M}2$ in Table~\ref{tab:DW-branes_M-theory}.

\subsubsection{Full brane intersection}
\label{sec:brane_intersection_M}

We now present the intersection of M2-branes, M5-branes and KK6-monopoles in M-theory that reproduces the AdS$_3$ flux vacua in its near-horizon limit, and has a locally Riemann-flat asymptotic region. However, we stress that the eleven-dimensional intersection constructed here is not the direct uplift of an arbitrary member of the ten-dimensional type IIA intersection in Section~\ref{sec:brane_intersection_IIA}. Rather, by virtue of (\ref{eta_8_def}), it corresponds to the subclass of type IIA configurations for which $F_{(2)}$ is closed, so that it admits a geometrical interpretation in terms of a constant metric flux in eleven dimensions. Both constructions nevertheless reproduce the corresponding AdS$_3$ flux vacua in their near-horizon regions.

Introducing again a set of $H$-functions depending on the overall transverse direction, $R$, the  eleven-dimensional metric takes the form
\begin{equation}
\label{11D_domain_wall}
\begin{array}{rcl}
ds_{11}^2 & = &  \left(H_2\right)^{-\frac{2}{3}}\left(H_{5}^{(1)} \, H_{5}^{(2)} \, H_{5}^{(3)} \right)^{-\frac{1}{3}}\left(H_{5}^{(4)} \, H_{5}^{(5)}\, H_{5}^{(6)} \, H_{5}^{(7)} \right)^{-\frac{1}{3}} \, ds_{2}^2 \\[6mm]
&+& \left(H_2\right)^{\frac{1}{3}}\left(H_{5}^{(1)} \, H_{5}^{(2)} \, H_{5}^{(3)} \right)^{\frac{2}{3}}\left(H_{5}^{(4)} \, H_{5}^{(5)}\, H_{5}^{(6)} \, H_{5}^{(7)} \right)^{\frac{2}{3}} \, \left(\displaystyle\prod_{i=1,2,3} H_{\textrm{KK}}^{(i)}\right)  \,  dR^2 
\\[6mm]
&+& \left(H_2\right)^{\frac{1}{3}} \left(\displaystyle\prod_{A=1}^{7} H_{5}^{(A)}\right)^{-\frac{1}{3}}\,H_{5}^{(1)}\,\,H_{\textrm{KK}}^{(1)}
\,
\left[ H_{5}^{(6)}\,H_{5}^{(7)}
\, \left(\eta^{1}\right)^{2} 
+
H_{5}^{(4)}\,H_{5}^{(5)}
\, \left(\eta^{2}\right)^{2} \right] \\[6mm]
&+& \left(H_2\right)^{\frac{1}{3}} \left(\displaystyle\prod_{A=1}^{7} H_{5}^{(A)}\right)^{-\frac{1}{3}}\,H_{5}^{(2)}\,\,H_{\textrm{KK}}^{(2)}
\,
\left[ H_{5}^{(5)}\,H_{5}^{(7)}
\, \left(\eta^{3}\right)^{2} 
+
H_{5}^{(4)}\,H_{5}^{(6)}
\, \left(\eta^{4}\right)^{2} \right] \\[6mm]
&+& \left(H_2\right)^{\frac{1}{3}} \left(\displaystyle\prod_{A=1}^{7} H_{5}^{(A)}\right)^{-\frac{1}{3}}\,H_{5}^{(3)}\,\,H_{\textrm{KK}}^{(3)}
\,
\left[ H_{5}^{(5)}\,H_{5}^{(6)}
\, \left(\eta^{5}\right)^{2} 
+
H_{5}^{(4)}\,H_{5}^{(7)}
\, \left(\eta^{6}\right)^{2} \right] \\[6mm]
&+&  \left(H_2\right)^{-\frac{2}{3}}\left(H_{5}^{(1)} \, H_{5}^{(2)} \, H_{5}^{(3)} \right)^{\frac{2}{3}}\left(H_{5}^{(4)} \, H_{5}^{(5)}\, H_{5}^{(6)} \, H_{5}^{(7)} \right)^{\frac{2}{3}} \, \left(\eta^{7}\right)^{2} \\[6mm]
&+&  \left(H_2\right)^{\frac{1}{3}}\left(H_{5}^{(1)} \, H_{5}^{(2)} \, H_{5}^{(3)} \right)^{\frac{2}{3}}\left(H_{5}^{(4)} \, H_{5}^{(5)}\, H_{5}^{(6)} \, H_{5}^{(7)} \right)^{-\frac{1}{3}} \, \left(\displaystyle\prod_{i=1,2,3} H_{\textrm{KK}}^{(i)}\right)^{-1}  \, \left(\eta^{8}\right)^{2} \ .
\end{array}
\end{equation}
The four-form field strength can be written as
\begin{equation}
G_{(4)} = G_{(4)}^{(ele)} \, + \, G_{(4)}^{(mag)} \ ,
\end{equation}
with electric and magnetic pieces given by
\begin{equation}
\label{Full_Domain_wall_fluxes_11D}
    \begin{array}{rcl}
    G_{(4)}^{(ele)} &=&  d\left(H_{2}^{-1}\right)\wedge dt \wedge dx \wedge \eta^7 \ , \\[4mm]
    G_{(4)}^{(mag)} &=& -\dfrac{\left(H_{5}^{(1)}\right)'}{H_{\textrm{KK}}^{(2)}\,H_{\textrm{KK}}^{(3)}}  \, \eta^{1278} -\dfrac{\left(H_{5}^{(2)}\right)'}{H_{\textrm{KK}}^{(1)}\,H_{\textrm{KK}}^{(3)}}  \eta^{3478}   -\dfrac{\left(H_{5}^{(3)}\right)'}{H_{\textrm{KK}}^{(1)}\,H_{\textrm{KK}}^{(2)}}  \, \eta^{5678} \\[8mm]
    && - \left(H_{5}^{(4)}\right)' \, \eta^{2467}  + \left(H_{5}^{(5)}\right)' \, \eta^{2357}  + \left(H_{5}^{(6)}\right)' \, \eta^{4517}  + \left(H_{5}^{(7)}\right)' \, \eta^{6137}  \ .
\end{array}
\end{equation}
This time, the absence of DBI-like sources in the equations of motion (see Appendix~\ref{app:11D_EOMs}) for the KK6-monopoles further requires constant fluxes 
\begin{equation}
\begin{array}{lclclcrl}
f_{21}\,=\,-\dfrac{\left(H_{\textrm{KK}}^{(1)}\right)'}{H_{5}^{(2)}\,H_{5}^{(3)}} & \,\,\, , \,\,\, &  f_{22}\,=\,-\dfrac{\left(H_\textrm{KK}^{(2)}\right)'}{H_{5}^{(1)}\,H_{5}^{(3)}} & \,\,\, , \,\,\, &  f_{23}\,=\,-\dfrac{\left(H_\textrm{KK}^{(3)}\right)'}{H_{5}^{(1)}\,H_{5}^{(2)}}  & .
\end{array}
\end{equation}
Consequently, the corresponding $H_{\textrm{KK}}^{(k)}$ functions are no longer independent. Instead, they are determined by the $H_{5}^{(k)}$ as
\begin{equation}
\label{No_KK_condition_11D}
\begin{array}{lclclcr}
H_{\textrm{KK}}^{(1)}\,=\,-f_{21}\,\displaystyle\int {H_{5}^{(2)}\,H_{5}^{(3)}} & , &  H_{\textrm{KK}}^{(2)}\,=\,-f_{22}\,\displaystyle\int {H_{5}^{(1)}\,H_{5}^{(3)}} & , &  H_{\textrm{KK}}^{(3)}\,=\,-f_{23}\,\displaystyle\int {H_{5}^{(1)}\,H_{5}^{(2)}}  \ .
\end{array}
\end{equation}
The intersection (\ref{11D_domain_wall})-(\ref{No_KK_condition_11D}) solves the M-theory equations of motion given in Appendix~\ref{app:11D_EOMs}, including both background and domain-wall sources, for arbitrary (sufficiently regular) $H$-functions satisfying (\ref{No_KK_condition_11D}).

\subsubsection{AdS$_{3}$ and asymptotic regions}

The $H$-functions for the M5$^{(4,5,6,7)}$-branes and M$2$-brane in Table \ref{tab:DW-branes_M-theory} associated with unrestricted fluxes are taken to be harmonic, namely,
\begin{equation}
\label{H5-functions_color_M}
H_{5}^{(4)} = 1 - f_{41} \, R 
\hspace{4mm} , \hspace{4mm}
H_{5}^{(5)} = 1 - f_{42} \, R
\hspace{4mm} , \hspace{4mm}
H_{5}^{(6)} = 1 - f_{43} \, R
\hspace{4mm} , \hspace{4mm}
H_{5}^{(7)} = 1 - f_{44} \, R \ ,
\end{equation}
and
\begin{equation}
\label{H2-functions_color_M}
H_{2} = 1 - f_{6} \, R \ .
\end{equation}
Our \textit{choice} of non-harmonic $H$-functions for the M5$^{(1,2,3)}$-branes will be of the same type as done in Section~\ref{sec:AdS&Asymp_limits_IIA}. Namely, we will take
\begin{equation}
\label{HNS_123_choice_M}
H_{5}^{(1)} = c_1 \,  R^{b_1-1} \big( 1 + R \big)
\quad , \quad
H_{5}^{(2)} = c_2 \, R^{b_2-1} \big( 1 +  R \big)
\quad , \quad
H_{5}^{(3)} = c_3 \,  R^{b_3-1} \big( 1 +  R \big) \ .
\end{equation}
Once the $H$-functions in (\ref{HNS_123_choice_M}) for the M5$^{(1,2,3)}$-branes are provided, the $H$-functions for the KK6$^{(1,2,3)}$-monopoles are obtained by integrating (\ref{No_KK_condition_11D}). The integration constants in the $H$-functions for the KK6$^{(1,2,3)}$-monopoles are then fixed by requiring the recovery of the AdS$_3$ flux vacua in the near-horizon limit.

In order to recover the $\,\textrm{AdS}_{3} \times \mathcal{M}_{8}\,$ flux vacua in the near-horizon region at $\,R \to \infty$, we must set
\begin{equation}
\label{b_exponents_near_horizon_M}
\begin{array}{lclclc}
b_1 = -2 + 2 \dfrac{f_{21}}{P_1(x)} & , &  b_2 = -2 + 2 \dfrac{f_{22}}{P_2(x)} & , &  b_3 = -2 + 2 \dfrac{f_{23}}{P_3(x)} \ ,
\end{array}
\end{equation}
and
\begin{equation}
\label{c_exponents_near_horizon_M}
c_1 \, c_2 \, c_3 = \frac{24 x}{P(x)}\ ,
\end{equation}
which remarkably, coincide with (\ref{a&b_exponents_near_horizon}) and (\ref{c_exponents_near_horizon}).
Again, combining (\ref{b_exponents_near_horizon_M}) with the constraint (\ref{rational_equation}), one can show that
\begin{equation}
\label{eq_b123=-3_M}
b_{1} + b_{2} + b_{3} = -3 \ .
\end{equation}
In the asymptotic region $\,R \rightarrow 0$, the $H$-functions in (\ref{H5-functions_color_M})-(\ref{HNS_123_choice_M}) behave as
\begin{equation}
H_{5}^{(4)}\big|_{0} \sim 1
\hspace{5mm} , \hspace{5mm}
H_{5}^{(5)}\big|_{0} \sim 1 
\hspace{5mm} , \hspace{5mm}
H_{5}^{(6)}\big|_{0} \sim 1 \ 
\hspace{5mm} , \hspace{5mm}
H_{5}^{(7)}\big|_{0} \sim 1 
\hspace{5mm} , \hspace{5mm}
H_{2}\big|_{0} \sim 1  \ ,
\end{equation}
and
\begin{equation}
\label{H5_123_scalings_asymptotic}
H_{5}^{(1)}\big|_{0} \sim  \, R^{b_{1}-1} 
\hspace{4mm} , \hspace{4mm}
H_{5}^{(2)}\big|_{0} \sim  \, R^{b_{2}-1} 
\hspace{4mm} , \hspace{4mm}
H_{5}^{(3)}\big|_{0} \sim  \, R^{b_{3}-1}  \ .
\end{equation}
Then, from (\ref{No_KK_condition_11D}) and using (\ref{eq_b123=-3_M}), one finds
\begin{equation}
\label{HKK_scalings_asymptotic}
H_{\textrm{KK}}^{(1)}\big|_{0} \sim  \, R^{-b_{1}-4} 
\hspace{4mm} , \hspace{4mm}
H_{\textrm{KK}}^{(2)}\big|_{0} \sim  \, R^{-b_{2}-4} 
\hspace{4mm} , \hspace{4mm}
H_{\textrm{KK}}^{(3)}\big|_{0} \sim  \, R^{-b_{3}-4}  \ .
\end{equation}
As in the type IIA case, the asymptotic region is free of tidal forces for radially freely falling observers, with the Riemann tensor components decaying as $\,R^{11}\,$ and $\,R^{9}\,$ in the static and freely falling orthonormal frames, respectively.

\section{The fate of spacetime-filling sources}
\label{sec:Discussion}

Let us close the work with a discussion on how the brane intersections interpolate between the near-horizon $\textrm{AdS}_{3}\times\mathcal{M}_{7}$ geometry and the asymptotically (locally) Riemann-flat region, as we believe that the mechanism behind this transition goes beyond the particular constructions presented here.

Spacetime-filling O-planes have been argued to be a necessary ingredient for scale separation. It was shown in \cite{Gautason:2015tig} that, in the absence of negative-tension sources, scale-separated vacua are excluded in eleven-dimensional supergravity and can only arise in type II supergravity together with large dilaton gradients, which are absent in the present constructions. Conversely, O-planes contributing at leading order to the scalar potential imply scale separation in the weak coupling or large volume limit \cite{Tringas:2025uyg}. In our setup, the O-plane charge is carried by the $\,\widetilde{\textrm{O}4}/\widetilde{\textrm{D}4}^{(1,2,3)}\,$ sources of Table \ref{tab:sources_IIA} or, from the M-theory perspective, by the $\,\widetilde{\textrm{OM}5}/\widetilde{\textrm{M}5}^{(1,2,3)}\,$ sources of Table \ref{tab:sources_M-theory}.  These sources must therefore be present in the near-horizon region ($R \to \infty$) to allow for the scale-separated vacua to exist, whereas, as we explicitly show below, their net charge vanishes in the asymptotically (locally) Riemann-flat region ($R\to0$) of our solutions. Hence, the source charge must transition from a non-vanishing value in the throat to zero far away from it. However, since these sources extend along the direction $\,R\,$ -- which is transverse to all the domain-wall branes -- rather than being localised at some position $\,R=R_0\,$, their charge cannot simply disappear at a given value of $\,R\,$. Instead, any variation of their net charge along $\,R\,$ must be compensated by other contributions to the higher-dimensional charge conservation equations. As we show below, these equations identify the domain-wall branes involved in such a transfer of charge.

\subsection*{Type IIA picture}

Let us first consider the type IIA brane intersection in Section~\ref{sec:brane_intersection_IIA}. For the explicit solutions constructed there, the norms of the fluxes, $\,|H_{(3)}|\,$ and $\,|F_{(p)}|$, as well as those of their exterior derivatives, $\,|dH_{(3)}|\,$ and $\,|dF_{(p)}|$, vanish in the asymptotic limit $\,R\to0\,$. Accordingly, all brane densities vanish asymptotically. Thus, while the near-horizon AdS$_3$ geometry is supported by negative net spacetime-filling source charges, no such net charges survive in the asymptotically Riemann-flat region.

Let us elaborate more on this observation. Acting with the exterior derivative on the Bianchi identities in (\ref{IIA_BI_Fluxes}) yields
\begin{equation}
\label{integrability_JO4D4}
d\left(\displaystyle\sum_{k=1}^{3}\tilde{J}^{\widetilde{\textrm{O}4}/\widetilde{\textrm{D}4}}_{(k)}\right) \, = \, H_{(3)}\wedge\left(\sum_{k=1}^{3}J^{\textrm{D}6}_{(k)}\right) \, - \, \left(\sum_{k=1}^{3}J^{\textrm{NS}5}_{(k)}\right)\wedge F_{(2)}\ ,
\end{equation}
where we have used that the currents $\,J^{\textrm{D}4}_{(k)}\,$ are closed, as follows from their form in (\ref{currents_branes}). Upon substituting the explicit form (\ref{currents_branes}) of the remaining currents, equation (\ref{integrability_JO4D4}) implies
\begin{equation}
\begin{array}{lclr}
\displaystyle\sum_{k=1}^{3}\partial_{R}\,\tilde{j}_{4(k)}\,\sigma_{k}& = &-\,H_{(3)}\wedge\left(\displaystyle\sum_{k=1}^{3}j_{6(k)}\,J_{k}\right)\,-\,F_{(2)}\wedge\left(\displaystyle\sum_{k=1}^{3}j_{5(k)}\,J_{k}\right)\wedge\eta^{7} & ,\\[6mm]
\displaystyle\sum_{k=1}^{3}\tilde{j}_{4(k)}\Big|_{\textrm{AdS}_{3}}\,\sigma_{k} & = &-\displaystyle\int_{0}^{\infty}dR\,\left[H_{(3)}\wedge\sum_{k=1}^{3}j_{6(k)}\,J_{k}\,+\,F_{(2)}\wedge\sum_{k=1}^{3}j_{5(k)}\,J_{k}\wedge\eta^{7}\right] & ,
\end{array}
\end{equation}
where the subscript $\,\textrm{AdS}_{3}\,$ denotes the near-horizon value ($R\to\infty$) and we have used that the spacetime-filling source currents vanish in the asymptotic region ($R\to0$). The first relation states that the source charge can only change where D$6$ or NS$5$ domain-wall branes are present. The second relation shows that a flux-weighted combination of the integrated domain-wall currents is fixed by the non-vanishing spacetime-filling source charge in the near-horizon AdS$_3$ region. Hence, at the level of the smeared-source description, the spacetime-filling source charge is compensated by D6 or NS5 domain-wall branes, whose currents must therefore be non-vanishing somewhere along the radial direction $R$.

\subsection*{M-theory picture}

Let us now turn to the M-theory brane intersection constructed in Section~\ref{sec:brane_intersection_M}. As in the type IIA case, the norms of the four-form flux, $\,|G_{(4)}|$, and its exterior derivative, $\,|dG_{(4)}|$, vanish in the asymptotic limit $\,R\to0$. Accordingly, all the M-brane densities, including the negative net spacetime-filling source charge required to support the near-horizon AdS$_3$ geometry, vanish when approaching the asymptotically Riemann-flat region.

Acting this time with the \textit{twisted} exterior derivative, which still satisfies $d^2=0$, on the Bianchi identity in (\ref{11D_BI_Fluxes}) yields
\begin{equation}
\label{integrability_JO5M5}
\displaystyle\sum_{k=1}^{3}d\tilde{J}^{\widetilde{\textrm{OM}5}/\widetilde{\textrm{M}5}}_{(k)} = - \displaystyle\sum_{k=1}^{7}  dJ^{\textrm{M}5}_{(k)} \ .
\end{equation}
Plugging the explicit form of the currents in (\ref{currents_11D}) schematically gives\footnote{Recall that $d\omega=0$ so no KK6-monopole currents are required.}
\begin{equation}
\displaystyle\sum_{k=1}^{3} \partial_{R} \, \tilde{j}_{5(k)}  = - \, \omega \cdot \displaystyle\sum_{k=1}^{3}  j_{5(k)} 
\quad \Longrightarrow \quad
\displaystyle\sum_{k=1}^{3} \tilde{j}_{5(k)} \Big|_{\textrm{AdS}_{3}} = - \int_{0}^{\infty} dR \, \left[ \omega \cdot \displaystyle\sum_{k=1}^{3}  j_{5(k)} \right] \ ,
\end{equation}
where again we have used that the spacetime-filling source currents vanish in the asymptotic region ($R\to0$). The first relation states that the source charge can only change where domain-wall M5$^{(1,2,3)}$-branes are present. The second relation shows that a geometric-flux-weighted combination of the domain-wall M5-brane currents is fixed by the non-vanishing spacetime-filling source charge in the near-horizon AdS$_3$ vacuum. Hence, the transfer of spacetime-filling source charge requires non-vanishing domain-wall M5$^{(1,2,3)}$-brane currents somewhere along the radial direction $R$.

\subsection*{The transition region}

\begin{figure}[t]
\begin{center}
\includegraphics[width=0.49\textwidth]{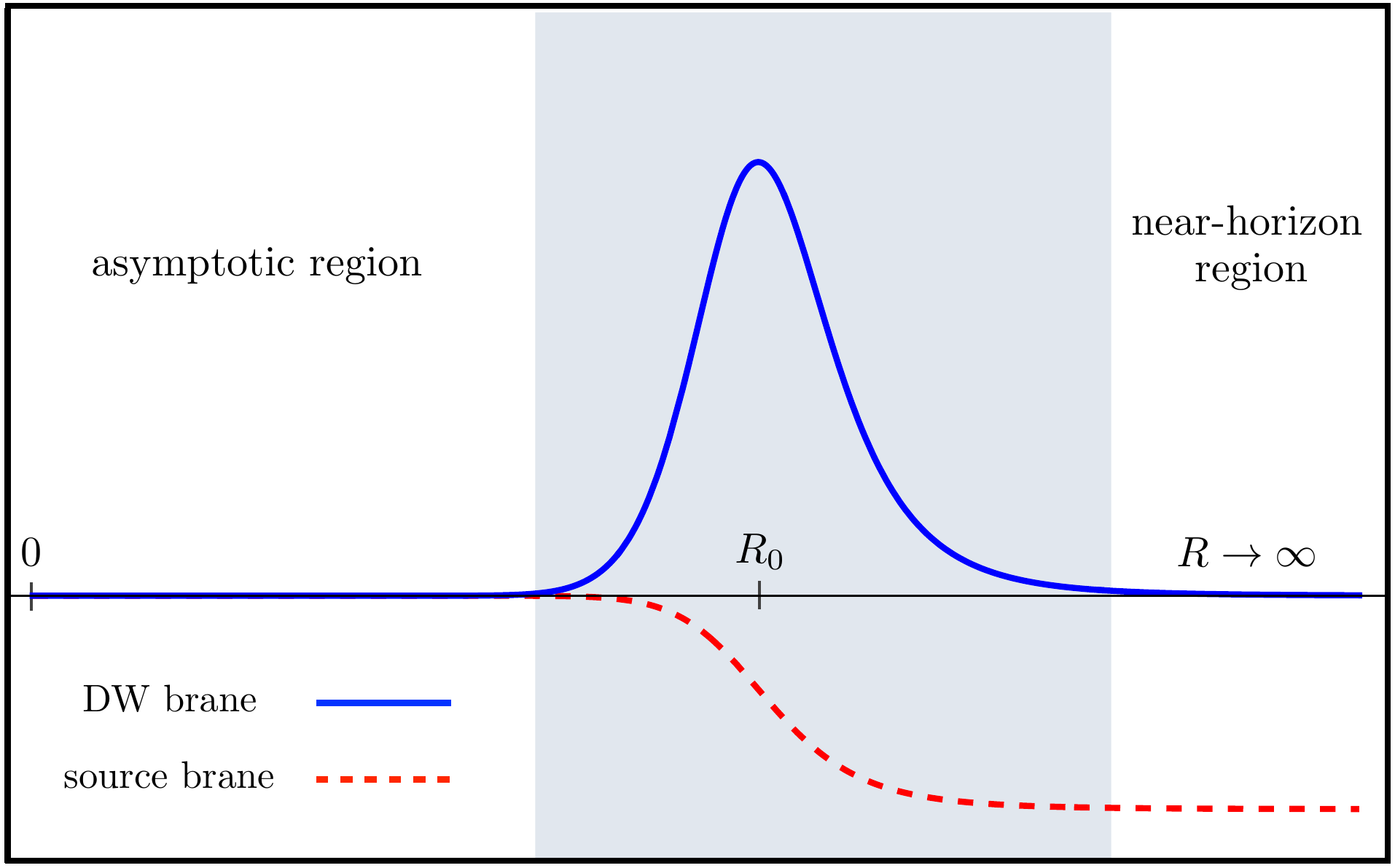} 
\includegraphics[width=0.49\textwidth]{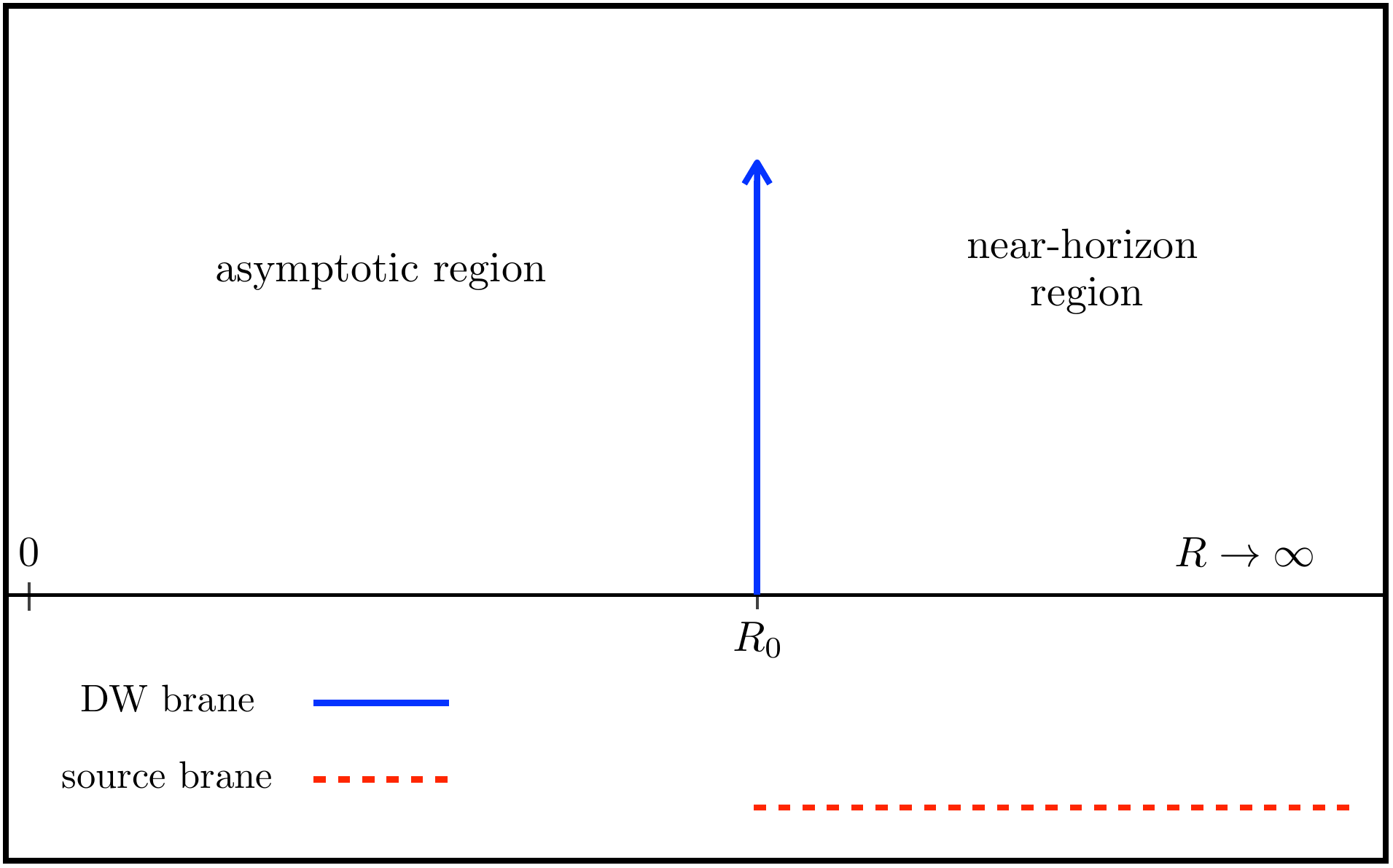} 
\end{center}
\caption{The plots schematically illustrate the transition between an asymptotic region ($R\to0$) with vanishing net spacetime-filling source charge and a near-horizon region ($R\to\infty$) supporting the $\,\textrm{AdS}_3 \times \mathcal{M}_7\,$ (or $\mathcal{M}_8$) flux vacua with non-zero flux-induced tadpoles. Left plot: A smooth transition occurs in the shaded region around $R_0$, where both types of branes are present. Right plot: A sharp transition occurs at $R=R_0$, where the domain-wall brane current is localised.}
\label{fig:brane-flux_transition}
\end{figure}

The location of the domain-wall branes -- both in the type IIA and M-theory pictures -- is not fixed and depends on the choice of $H$-functions. At the level of the brane currents, the transition may be spread over a range of the transverse coordinate $\,R\,$ or modelled as sharp, at a single value $\,R=R_0$. In the former case, the domain-wall charge is distributed along $R$, and the spacetime-filling source charge varies continuously. In the latter case, the domain-wall branes are modelled as a stack localised at $R=R_0$ (though still smeared over the internal directions), across which the fluxes they generate and the spacetime-filling source charge jump. These two types of transition are schematically depicted in Figure~\ref{fig:brane-flux_transition}.

Summarising, the picture emerging from the above analysis suggests that the presence of objects capable of compensating spacetime-filling source charge is not an artifact of our particular construction. Whenever a scale-separated AdS throat supported by a non-vanishing orientifold charge is embedded into an asymptotic region in which this charge vanishes, charge conservation requires additional source currents along the interpolation. The nature of the corresponding objects is model dependent: they are D6- and/or NS5-branes in the massless type IIA construction presented here, M5-branes in its M-theory incarnation, and D5-branes in the dual type IIB description of \cite{Arboleya:2026irl}. Whether the supergravity configurations constructed here admit a \textit{fully} localised microscopic realisation, with branes localised also in the internal space, remains an open question. Addressing this issue would provide a deeper understanding of the microscopic brane origin of scale-separated AdS$_3$ flux vacua and is left for future work.

\section*{Acknowledgements}

We are grateful to Yolanda Lozano and Niall Macpherson for conversations. \'AA, AG and GS are partially supported by the grants from the Spanish government MCIU-22-PID2021-123021NB-I00 and MCIU-25-PID2024-161500NB-I00. The work of \'AA is also supported by the Severo Ochoa fellowship NAC-AT-PUB-ASV-2025 BP24-134. The work of C.R.-D is financed in part by the Coordenação de Aperfeiçoamento de Pessoal de Nível Superior (CAPES) and the Fundação de Amparo à Pesquisa e Inovação do Espírito Santo (FAPES). C.R.-D also acknowledges the Centro Brasileiro de Pesquisas Físicas (CBPF) and the University of Oviedo for their hospitality, and for providing a stimulating research environment. The work of GS is supported by “Angelo Della Riccia” Foundation.


\appendix

\section{Type IIA supergravity with smeared sources}
\label{app:10D_EOMs_IIA}

The bosonic pseudo-action of massive type IIA supergravity in the ten-dimensional string frame reads
\begin{equation}
\label{action_IIA}
\begin{array}{lcl}
2\kappa_{10}^{2} \, S_{\textrm{IIA}} & = & \displaystyle\int d^{10}x \, \sqrt{-G} \, \left[e^{-2\Phi}\Big(R \, + \, 4  (\partial\Phi)^{2}
\, - \, \frac{1}{2} |H_{(3)}|^{2} \Big) \, - \, \frac{1}{4} \sum\limits_{p=0,2,4,6,8} |F_{(p)}|^{2}\right] \\[2mm]
&  + &   S_{\textrm{loc}} \ ,
\end{array}
\end{equation}
where $\,\Phi\,$ denotes the type IIA dilaton, and $\,H_{(3)}\,$ and $\,F_{(p)}\,$ denote the NSNS and RR field strengths, respectively. We use conventions where $\,|H_{(3)}|^{2} \ \equiv \ \frac{1}{3!} \, H_{MNP} H^{MNP}\,$ and $\,|F_{(p)}|^{2} \ \equiv \ \frac{1}{p!} \, F_{M_{1}\dots M_{p}} F^{M_{1}\dots M_{p}}\,$ with $\,M=0,...,9$. The localised source action is the sum of the Dirac--Born--Infeld (DBI) and Wess--Zumino (WZ) contributions from all sources
\begin{equation}
S_{\textrm{loc}} = \displaystyle\sum_{p}\sum_{k} \left(S_{\textrm{WZ}\,(p)}^{(k)} + S_{\textrm{DBI}\,(p)}^{(k)}\right) \, .
\end{equation}
The WZ terms for the D-branes, O-planes and NS5-branes take the form
\begin{equation}
\begin{array}{lcl}
    S^{(k)}_{\textrm{WZ}\,(p)} & = &\epsilon_p \displaystyle\int_{10\textrm{D}}\,C_{(p+1)}\wedge J^{\textrm{O}p/\textrm{D}p}_{(k)}  \,\,=\,\,  2\kappa_{10}^2 \, \big(N_{\textrm{D}p}^{(k)}-2^{p-4}N_{\textrm{O}p}^{(k)} \big) \, T_{\textrm{D}p} \, \displaystyle\int_{\textrm{WV($\textrm{O}p$/$\textrm{D}p^{(k)}$)}}\,C_{(p+1)}   \ , \\[6mm]
    
    S^{(k)}_{\textrm{WZ}\,(\tilde{p})} & = & \displaystyle\int_{10\textrm{D}}\,C_{(p+1)}\wedge \tilde{J}^{\widetilde{\textrm{O}p}/\widetilde{\textrm{D}p}}_{(k)}  \,\,=\,\,  2\kappa_{10}^2 \, \big(N_{\widetilde{\textrm{D}p}}^{(k)}-2^{p-4}N_{\widetilde{\textrm{O}p}}^{(k)} \big) \, T_{\textrm{D}p} \, \displaystyle\int_{\textrm{WV($\widetilde{\textrm{O}p}$/$\widetilde{\textrm{D}p}^{(k)}$)}}\,C_{(p+1)}  \ , \\[6mm]
    
    S^{\textrm{NS}5(k)}_{\textrm{WZ}} & = & -\displaystyle\int_{10\textrm{D}}\,B_{(6)}\wedge J^{\textrm{NS}5}_{(k)}  \,\,=\,\,  2\kappa_{10}^2 \, N_{\textrm{NS}5}^{(k)} \, T_{\textrm{NS}5} \, \displaystyle\int_{\textrm{WV($\textrm{NS}5^{(k)}$)}}\,B_{(6)}   \ ,
\end{array}
\end{equation}
where $\,\epsilon_p=(-1)^{\frac{p}{2}}\,$, and $\,\tilde{J}^{\widetilde{\textrm{O}4}/\widetilde{\textrm{D}4}}_{(k)}\,$ , $\,J^{\textrm{D}4}_{(k)}\,$, $\,J^{\textrm{D}6}_{(k)}\,$ , $\,J^{\textrm{D}2}\,$ and $\,J^{\textrm{NS}5}_{(k)}\,$ denote the smearing currents associated with the different classes of sources.  To express these currents explicitly, we introduce the differential forms defining a torsion-free $\textrm{SU}(3)$-structure on $\,\textrm{T}^{7}$,
\begin{equation}
\label{v,J,Omega-forms_rigid}
\begin{array}{lclclclclclc}
v & = &  \eta^{7} & \hspace{5mm} , \hspace{5mm} &
J & = & \displaystyle\sum_{k=1}^{3}J_{k}   & \hspace{5mm} , \hspace{5mm} &
\Omega & = &  \displaystyle\sum_{k=1}^{4}\Omega_{k} &  , 
\end{array}
\end{equation}
where
\begin{equation}
    \begin{array}{c}
         J_{k} \;=\; \eta^{2k-1}\wedge\eta^{2k} \ , 
     \end{array}
\end{equation}
and
\begin{equation}
    \begin{array}{c}
        \Omega_{k+1} \,=\, -\tfrac{1}{2}\,\epsilon_{kjl}\left(\eta^{2k-1}\wedge\eta^{2j}\wedge\eta^{2l}-i\,\eta^{2k}\wedge\eta^{2j-1}\wedge\eta^{2l-1}\right) \hspace{4mm},\hspace{4mm}  \Omega_{1}=\eta^{135}-i\,\eta^{246}\ ,
    \end{array}
\end{equation}
with $\,j,k,l=1,2,3\,$. In terms of these $\textrm{SU}(3)$-structure forms, the smearing currents read 
\begin{equation}
\label{currents_branes}
\begin{gathered}
    J^{\textrm{D}4}_{(k)} \,  =\, j_{4(k)}\, dR\,\wedge\,\left[-\textrm{Im}(\Omega)_{k}\right]\wedge\,v\quad , \quad
    \tilde{J}^{\widetilde{
    \textrm{O}4}/\widetilde{\textrm{D}4}}_{(k)} \,  =\, \tilde{j}_{4(k)}\,\sigma_{k}\ , \\[2mm]
    J^{\textrm{D}2} \,  =\, j_{2}\,\tfrac{1}{3!}\, dR\,\wedge\,J\wedge\,J\wedge\,J \quad , \quad J^{\textrm{NS}5}_{(k)}\,=\,j_{5(k)}\,dR\,\wedge J_{k}\,\wedge\,v  \quad , \quad J^{
    \textrm{D}6}_{(k)} \,  =\, j_{6(k)}\, dR\,\wedge\,J_{k} \, ,
\end{gathered}
\end{equation}
where we have defined $\,\sigma_{k}\equiv\frac12|\epsilon^{klm}|\,J_{l}\,\wedge J_{m}\,\wedge\,v\,$. 
\\

\noindent The DBI contributions are given by
\begin{equation}
\begin{array}{lcll}
S^{(k)}_{\textrm{DBI}\,(p)} & = & - j_{p(k)}\,\displaystyle\int d^{10}x \ e^{- \Phi} \sqrt{- G^{(p+1)\textrm{D}}_{(k)}} & \\[2mm]
& = &  2\kappa_{10}^2 \, \left (2^{p-4}N_{\textrm{O}p}^{(k)} - N_{\textrm{D}p}^{(k)} \right )  \, T_{\textrm{D}p} \displaystyle\int_{\textrm{WV($\textrm{O}p$/$\textrm{D}p^{(k)}$)}} d^{p+1}\sigma \ e^{- \Phi} \sqrt{- G^{(p+1)\textrm{D}}_{(k)}} \ , \\[6mm]
S^{(k)}_{\textrm{DBI}\,(\textrm{NS}5)} & = & - j_{5(k)}\,\displaystyle\int d^{10}x \ e^{-2 \Phi} \sqrt{- G^{6\textrm{D}}_{(k)}} & \\[2mm]
& = &  -2\kappa_{10}^2 \, N_{\textrm{NS}5}^{(k)}  \, T_{\textrm{NS}5} \displaystyle\int_{\textrm{WV($\textrm{NS}5$)}} d^{6}\sigma \ e^{-2\Phi} \sqrt{- G^{6\textrm{D}}_{(k)}} \ .
\end{array}
\end{equation}

Since \eqref{action_IIA} is a pseudo-action, it must be supplemented by the duality relations
\begin{equation}
\label{Hodge_Duality_Relations}
F_{(0)} = \star F_{(10)} 
\hspace{5mm} , \hspace{5mm}
F_{(2)} = - \star F_{(8)}
\hspace{5mm} , \hspace{5mm}
F_{(4)} = \star F_{(6)}
\hspace{5mm} , \hspace{5mm}
H_{(7)} = e^{-2\Phi}\,\star H_{(3)} \ .
\end{equation}
The RR and NSNS field strengths satisfy the following modified Bianchi identities
\begin{equation}
\label{IIA_BI_Fluxes}
\begin{array}{rcll}
d H_{(3)} & = & \displaystyle\sum_{k=1}^{3}J^{\textrm{NS}5}_{(k)} & ,\\[6pt]

d F_{(0)} & = & 0 & , \\[6pt]

d F_{(2)} - H_{(3)}\wedge F_{(0)} & = & \displaystyle\sum_{k=1}^{3}J^{\textrm{D}6}_{(k)} & , \\[6pt]

d F_{(4)} \,-\, H_{(3)} \wedge F_{(2)} & = & \displaystyle\sum_{k=1}^{4}J^{\textrm{D}4}_{(k)} \,+\, \displaystyle\sum_{k=1}^{3}\tilde{J}^{\widetilde{\textrm{O}4}/\widetilde{\textrm{D}4}}_{(k)} & .
\end{array}
\end{equation}
The remaining gauge-field equations are
\begin{equation}
\label{10d_EOM_gauge}
\begin{array}{rrclc}
 d H_{(7)} \ - \ \frac{1}{2} F_{(4)} \wedge F_{(4)} \ + \ F_{(6)} \wedge F_{(2)} \ - \ F_{(8)} \wedge F_{(0)}& = & 0 & , \\[2mm] 
d F_{(6)} \ - \ H_{(3)} \wedge F_{(4)} & = & J^{\textrm{D}2} & , \\[2mm]
d F_{(8)} \ - \ H_{(3)} \wedge F_{(6)} & = & 0 & .

\end{array}
\end{equation}
The dilaton equation of motion reads
\begin{equation}
\label{IIA_EOM_Dilaton}
\begin{array}{lcl}
2e^{-\Phi}\sqrt{-G}\left(R+4\,\Box\Phi-4\,(\partial\Phi)^2-\dfrac{|H_{(3)}|^2}{2}\right) & &  \\[4mm]
- \,\, j_{2}\,\sqrt{- G^{3\textrm{D}}}  
\,\,-\,\, \displaystyle\sum_{k=1}^{4}
j_{4(k)}\,\sqrt{- G^{5\textrm{D}}_{(k)}}
\,\,-\,\, \displaystyle\sum_{k=1}^{3}
j_{6(k)}\,\sqrt{- G^{7\textrm{D}}_{(k)}} & &  \\[4mm]
\,\, - \,\,
\displaystyle\sum_{k=1}^{3}
\tilde{j}_{4(k)}\,\sqrt{- G^{5\textrm{D}}_{(k)}} 
\,\, - \,\,2e^{-\Phi}\displaystyle\sum_{k=1}^{3} j_{5(k)}\,\sqrt{- G^{6\textrm{D}}_{(k)}} &=& 0 \ .
\end{array}
\end{equation}
Finally, the ten-dimensional Einstein equations take the form
\begin{equation}
\label{IIA_Einstein_Eq}
\begin{array}{rcl}
\sqrt{-G}\,\left[e^{-2\Phi}
\left(
R_{MN}
+ 2\,\nabla_M \nabla_N\Phi
-  \dfrac{1}{2 \cdot 2!} (H_{(3)}^2)_{MN}
\right) \right. &&  \\[6mm]
- \dfrac{1}{2} (F_{(2)}^2)_{MN} 
- \dfrac{1}{2 \cdot 3!} (F_{(4)}^2)_{MN}
\left. 
+ \dfrac{1}{4} G_{MN}
\left(|F_{(0)}|^2 + |F_{(2)}|^2 + |F_{(4)}|^2\right)\right] && \\[6mm]
+ j_{2}\,e^{-\Phi}\sqrt{- G^{3\textrm{D}}}\left(\dfrac{1}{2}\,G^{3\textrm{D}}_{MN} 
-\dfrac{1}{4}G_{MN}\right)&& \\[6mm]
+ \displaystyle\sum_{k=1}^{4}\,j_{4(k)}\,e^{-\Phi}\sqrt{- G^{5\textrm{D}}_{(k)}}\left(\dfrac{1}{2}\,G^{5\textrm{D}}_{(k)\,MN} 
-\dfrac{1}{4}G_{MN}\right)&& \\[6mm]
+ \displaystyle\sum_{k=1}^{3}\,j_{6(k)}\,e^{-\Phi}\sqrt{- G^{7\textrm{D}}_{(k)}}\left(\dfrac{1}{2}\,G^{7\textrm{D}}_{(k)\,MN} 
-\dfrac{1}{4}G_{MN}\right)&& \\[6mm]
+ \displaystyle\sum_{k=1}^{3}\,\tilde{j}_{4(k)}\,e^{-\Phi}\sqrt{- G^{5\textrm{D}}_{(k)}}\left(\dfrac{1}{2}\,G^{5\textrm{D}}_{(k)\,MN} 
-\dfrac{1}{4}G_{MN}\right)&& \\[6mm]
+ \displaystyle\sum_{k=1}^{3}\,j_{5(k)}\,e^{-2\Phi}\sqrt{- G^{6\textrm{D}}_{(k)}}\left(\dfrac{1}{2}\,G^{6\textrm{D}}_{(k)\,MN} 
-\dfrac{1}{2}G_{MN}\right)&=& 0 \ .
\end{array}
\end{equation}

\section{Eleven-dimensional supergravity with smeared sources}
\label{app:11D_EOMs}

The bosonic action of eleven-dimensional supergravity reads

\begin{equation}
\label{action_11D_SUGRA}
2\kappa_{11}^{2} \, S_{\textrm{11D}} \; = \; \displaystyle\int d^{11}x \, \sqrt{-G} \, \left[R 
\, - \, \frac{1}{2} |G_{(4)}|^{2} \right] \, - \, \displaystyle\int\dfrac{1}{6}A_{(3)}\wedge G_{(4)}\wedge G_{(4)} \, + \,   S_{\textrm{loc}} \ ,
\end{equation}
where $\,|G_{(4)}|^{2} \ \equiv \ \frac{1}{4!} \, G_{M_{1}\dots M_{4}} G^{M_{1}\dots M_{4}}\,$ with $\,M=0,...,10$. The localised source action comprises the WZ and DBI contributions
\begin{equation}
S_{\textrm{loc}} = \displaystyle\sum_{k} \left(S_{\textrm{WZ}\,(\textrm{M}5)}^{(k)} + S_{\textrm{DBI}\,(\textrm{M}5)}^{(k)}\right) \,+\,S_{\textrm{WZ}\,(\textrm{M}2)} + S_{\textrm{DBI}\,(\textrm{M}2)}\, ,
\end{equation}
with the WZ terms given by
\begin{equation}
\begin{array}{lcl}
    S_{\textrm{WZ}\,(\textrm{M}2)} & = & -\displaystyle\int_{11\textrm{D}}\,A_{(3)}\wedge J^{\textrm{M}2} \,\, = \,\, 2\kappa_{11}^2 \, N_{\textrm{M}2} \, T_{\textrm{M}2} \, \displaystyle\int_{\textrm{WV($\textrm{M}2$)}}\,A_{(3)}   \ ,  \\[6mm]
    S^{(k)}_{\textrm{WZ}\,(\textrm{M}5)} & = & \displaystyle\int_{11\textrm{D}}\,A_{(6)}\wedge J^{\textrm{M}5}_{(k)} \,\, = \,\, 2\kappa_{11}^2 \, N_{\textrm{M}5}^{(k)}  \, T_{\textrm{M}5} \, \displaystyle\int_{\textrm{WV($\textrm{M}5^{(k)}$)}}\,A_{(6)}   \ ,  \\[6mm]
    S^{(k)}_{\textrm{WZ}\,(\widetilde{\textrm{M}5})} & = & \displaystyle\int_{11\textrm{D}}\,A_{(6)}\wedge \tilde{J}^{\widetilde{\textrm{OM}5}/\widetilde{\textrm{M}5}}_{(k)} \,\, = \,\, -2\kappa_{11}^2 \, \big(N_{\widetilde{\textrm{OM}5}}^{(k)} - N_{\widetilde{\textrm{M}5}}^{(k)} \big) \, T_{\textrm{M}5} \, \displaystyle\int_{\textrm{WV($\widetilde{\textrm{OM}5}$/$\widetilde{\textrm{M}5}^{(k)}$)}}\,A_{(6)} \ .
\end{array}
\end{equation}
Here, $\,J^{\textrm{M}2}\,$, $\,J^{\textrm{M}5}_{(k)}\,$ and $\,\tilde{J}^{\widetilde{\textrm{OM}5}/\widetilde{\textrm{M}5}}_{(k)}\,$  denote the smearing currents for the M2-branes and the different classes of five-brane sources. In terms of the SU(3)-structure forms introduced in Appendix~\ref{app:10D_EOMs_IIA}, they read
\begin{equation}
\label{currents_11D}
\begin{array}{lclclclc}
    J^{\textrm{M}5}_{(k)} & = & j_{5(k)}\,dR\,\wedge J_{k}\,\wedge\,v\,\wedge\,\eta^8 & \quad , \quad &  J^{\textrm{M}2} &  = & j_{2}\,\frac{1}{3!}\, dR\,\wedge\,J\wedge\,J\wedge\,J\,\wedge\,\eta^8  &, \\[6pt]
    \tilde{J}^{\widetilde{\textrm{OM}5}/\widetilde{\textrm{M}5}}_{(k)} &  = & \tilde{j}_{5(k)}\,\sigma_{k} & \quad , \quad & J^{
    \textrm{M}5}_{(m)} & = & j_{5(m)}\, dR\,\wedge\,\left[-\textrm{Im}(\Omega)_{m-3}\right]\wedge\,v & ,
    \end{array}
\end{equation}
where $\,k=1,2,3\,$ and $\,m=4,5,6,7\,$. The forms $J_k$, $v$ and $\Omega_k$ are defined in \eqref{v,J,Omega-forms_rigid}, and $\,\sigma_{k}\equiv\frac12|\epsilon^{klm}|\,J_{l}\,\wedge J_{m}\,\wedge\,v\,$.
The DBI contributions take the form
\begin{equation}
\begin{array}{lcll}
S_{\textrm{DBI}\,(\textrm{M2})} & = & - j_{2}\,\displaystyle\int d^{11}x  \sqrt{- G^{3\textrm{D}}} \; = \;  - 2\kappa_{11}^2 \,  N_{\textrm{M}2} \, T_{\textrm{M}2} \displaystyle\int_{\textrm{WV($\textrm{M}2$)}} d^{3}\sigma  \sqrt{- G^{3\textrm{D}}} \ , \\[6mm]
S^{(k)}_{\textrm{DBI}\,(\textrm{M5})} & = & - j_{5(k)}\,\displaystyle\int d^{11}x  \sqrt{- G^{6\textrm{D}}_{(k)}} \; = \;  - 2\kappa_{11}^2 \,  N_{\textrm{M}5}^{(k)} \, T_{\textrm{M}5} \displaystyle\int_{\textrm{WV($\textrm{M}5^{(k)}$)}} d^{6}\sigma  \sqrt{- G^{6\textrm{D}}_{(k)}} \ , \\[6mm]
S^{(k)}_{\textrm{DBI}\,(\widetilde{\textrm{M}}5)} & = & - \tilde{j}_{5(k)}\,\displaystyle\int d^{11}x  \sqrt{- G^{6\textrm{D}}_{(k)}} & \\[2mm]
& = &  2\kappa_{11}^2 \, \big(N_{\widetilde{\textrm{OM}5}}^{(k)} - N_{\widetilde{\textrm{M}5}}^{(k)} \big)  \, T_{\textrm{M}5} \displaystyle\int_{\textrm{WV($\widetilde{\textrm{OM}5}$/$\widetilde{\textrm{M}5}^{(k)}$)}} d^{6}\sigma  \sqrt{- G^{6\textrm{D}}_{(k)}} \ .
\end{array}
\end{equation}
The Bianchi identity and equation of motion for the four-form field strength in the presence of sources are
\begin{equation}
\label{11D_BI_Fluxes}
d G_{(4)} = \displaystyle\sum_{k=1}^{7}J^{\textrm{M}5}_{(k)} \,+\, \displaystyle\sum_{k=1}^{3}\tilde{J}^{\widetilde{\textrm{OM}5}/\widetilde{\textrm{M}5}}_{(k)}
\qquad , \qquad
d \left(\star G_{(4)}\right) + \frac{1}{2} G_{(4)}\wedge G_{(4)}  =  -J^{\textrm{M}2} \ .
\end{equation}
Finally, the trace-reversed Einstein equations read
\begin{equation}
\label{Einstein_11D}
\begin{array}{rcl}
\sqrt{-G}\left(R_{MN} \,-\,\dfrac{1}{2}(G_{(4)}^2)_{MN} \,+\,\dfrac{1}{6}\,G_{MN}\,|G_{(4)}|^2\right) & &\\[6mm]
\,+\, j_{2}\,\sqrt{- G^{3\textrm{D}}}\left(\dfrac{1}{2}\,G^{3\textrm{D}}_{MN} 
-\dfrac{1}{6}G_{MN}\right)& &\\[6mm]
\,+\, \displaystyle\sum_{k=1}^{7}\,j_{5(k)}\,\sqrt{- G^{6\textrm{D}}_{(k)}}\left(\dfrac{1}{2}\,G^{6\textrm{D}}_{(k)\,MN} 
-\dfrac{1}{3}G_{MN}\right)  & &\\[6mm]
\,+\, \displaystyle\sum_{k=1}^{3}\,\tilde{j}_{5(k)}\,\sqrt{- G^{6\textrm{D}}_{(k)}}\left(\dfrac{1}{2}\,G^{(6\textrm{D})}_{(k)\,MN} 
-\dfrac{1}{3}G_{MN}\right) & = & 0  \ . 
\end{array}
\end{equation}

\bibliographystyle{JHEP}
\bibliography{references}

\providecommand{\href}[2]{#2}\begingroup\raggedright\begin{thebibliography}{10}

\bibitem{Gautason:2015tig}
F.~F. Gautason, M.~Schillo, T.~Van~Riet and M.~Williams, \emph{{Remarks on
  scale separation in flux vacua}},
  \href{http://dx.doi.org/10.1007/JHEP03(2016)061}{\emph{JHEP} {\bfseries 03}
  (2016) 061}, [\href{https://arxiv.org/abs/1512.00457}{{\ttfamily
  1512.00457}}].

\bibitem{Tringas:2025uyg}
G.~Tringas and T.~Wrase, \emph{{Scale separation from O-planes}},
  \href{http://dx.doi.org/10.1007/JHEP08(2025)073}{\emph{JHEP} {\bfseries 08}
  (2025) 073}, [\href{https://arxiv.org/abs/2504.15436}{{\ttfamily
  2504.15436}}].

\bibitem{Argurio:2002gv}
R.~Argurio, V.~L. Campos, G.~Ferretti and R.~Heise, \emph{{Freezing of moduli
  with fluxes in three-dimensions}},
  \href{http://dx.doi.org/10.1016/S0550-3213(02)00587-4}{\emph{Nucl. Phys. B}
  {\bfseries 640} (2002) 351--366},
  [\href{https://arxiv.org/abs/hep-th/0205295}{{\ttfamily hep-th/0205295}}].

\bibitem{Farakos:2020phe}
F.~Farakos, G.~Tringas and T.~Van~Riet, \emph{{No-scale and scale-separated
  flux vacua from IIA on G2 orientifolds}},
  \href{http://dx.doi.org/10.1140/epjc/s10052-020-8247-5}{\emph{Eur. Phys. J.
  C} {\bfseries 80} (2020) 659},
  [\href{https://arxiv.org/abs/2005.05246}{{\ttfamily 2005.05246}}].

\bibitem{Farakos:2023nms}
F.~Farakos, M.~Morittu and G.~Tringas, \emph{{On/off scale separation}},
  \href{http://dx.doi.org/10.1007/JHEP10(2023)067}{\emph{JHEP} {\bfseries 10}
  (2023) 067}, [\href{https://arxiv.org/abs/2304.14372}{{\ttfamily
  2304.14372}}].

\bibitem{Farakos:2023wps}
F.~Farakos and M.~Morittu, \emph{{Scale-separated AdS$_3\times $S$^1$ vacua
  from IIA orientifolds}},
  \href{http://dx.doi.org/10.1140/epjc/s10052-024-12427-z}{\emph{Eur. Phys. J.
  C} {\bfseries 84} (2024) 98},
  [\href{https://arxiv.org/abs/2311.08991}{{\ttfamily 2311.08991}}].

\bibitem{Tringas:2026ncg}
G.~Tringas, \emph{{T-dualities and scale-separated AdS$_3$ in massless IIA on
  $(X_6 \times S^1)/\mathbb{Z}_2$}},
  \href{https://arxiv.org/abs/2603.26615}{{\ttfamily 2603.26615}}.

\bibitem{Cribiori:2026uaz}
N.~Cribiori, F.~Farakos and A.~Zarafonitis, \emph{{Scale separation and partial
  supersymmetry breaking}},  \href{https://arxiv.org/abs/2611.13130}{{\ttfamily
  2611.13130}}.

\bibitem{Emelin:2021gzx}
M.~Emelin, F.~Farakos and G.~Tringas, \emph{{Three-dimensional flux vacua from
  IIB on co-calibrated G2 orientifolds}},
  \href{http://dx.doi.org/10.1140/epjc/s10052-021-09261-y}{\emph{Eur. Phys. J.
  C} {\bfseries 81} (2021) 456},
  [\href{https://arxiv.org/abs/2103.03282}{{\ttfamily 2103.03282}}].

\bibitem{Arboleya:2024vnp}
{\'A}.~Arboleya, A.~Guarino and M.~Morittu, \emph{{Type II orientifold flux
  vacua in 3D}}, \href{http://dx.doi.org/10.1007/JHEP12(2024)087}{\emph{JHEP}
  {\bfseries 12} (2024) 087},
  [\href{https://arxiv.org/abs/2408.01403}{{\ttfamily 2408.01403}}].

\bibitem{VanHemelryck:2025qok}
V.~Van~Hemelryck, \emph{{Supersymmetric scale-separated AdS$_{3}$ orientifold
  vacua of type IIB}},
  \href{http://dx.doi.org/10.1007/JHEP10(2025)109}{\emph{JHEP} {\bfseries 10}
  (2025) 109}, [\href{https://arxiv.org/abs/2502.04791}{{\ttfamily
  2502.04791}}].

\bibitem{Arboleya:2025ocb}
{\'A}.~Arboleya, A.~Guarino and M.~Morittu, \emph{{On type IIB AdS$_{3}$ flux
  vacua with scale separation and integer conformal dimensions}},  in
  \emph{{24th Hellenic School and Workshops on Elementary Particle Physics and
  Gravity}}, 4, 2025.
\newblock \href{https://arxiv.org/abs/2504.21508}{{\ttfamily 2504.21508}}.

\bibitem{Arboleya:2025lwu}
{\'A}.~Arboleya, A.~Guarino, M.~Morittu and G.~Sudano, \emph{{Open strings in
  type IIB AdS$_{3}$ flux vacua}},
  \href{http://dx.doi.org/10.1007/JHEP02(2026)068}{\emph{JHEP} {\bfseries 02}
  (2026) 068}, [\href{https://arxiv.org/abs/2507.18529}{{\ttfamily
  2507.18529}}].

\bibitem{Arboleya:2025jko}
{\'A}.~Arboleya, G.~Casagrande, A.~Guarino and M.~Morittu, \emph{{Taxonomy of
  type II orientifold flux vacua in 3D}},
  \href{http://dx.doi.org/10.1007/JHEP05(2026)260}{\emph{JHEP} {\bfseries 05}
  (2026) 260}, [\href{https://arxiv.org/abs/2512.13433}{{\ttfamily
  2512.13433}}].

\bibitem{Miao:2025rgf}
Z.~Miao, M.~Rajaguru, G.~Tringas and T.~Wrase, \emph{{T-dualities and
  scale-separated AdS$_{3}$ in type I}},
  \href{http://dx.doi.org/10.1007/JHEP07(2026)204}{\emph{JHEP} {\bfseries 07}
  (2026) 204}, [\href{https://arxiv.org/abs/2509.12801}{{\ttfamily
  2509.12801}}].

\bibitem{Tringas:2025bwe}
G.~Tringas and T.~Wrase, \emph{{Classical scale-separated AdS$_3$ vacua in
  heterotic string theory}},
  \href{https://arxiv.org/abs/2511.07781}{{\ttfamily 2511.07781}}.

\bibitem{Aikot:2026tzn}
A.~Aikot, Z.~Miao, G.~Tringas and T.~Wrase, \emph{{$G_2$ flux
  compactifications}},  \href{https://arxiv.org/abs/2605.06800}{{\ttfamily
  2605.06800}}.

\bibitem{Kounnas:2007dd}
C.~Kounnas, D.~Lust, P.~M. Petropoulos and D.~Tsimpis, \emph{{AdS4 flux vacua
  in type II superstrings and their domain-wall solutions}},
  \href{http://dx.doi.org/10.1088/1126-6708/2007/09/051}{\emph{JHEP} {\bfseries
  09} (2007) 051}, [\href{https://arxiv.org/abs/0707.4270}{{\ttfamily
  0707.4270}}].

\bibitem{Koerber:2008rx}
P.~Koerber, D.~Lust and D.~Tsimpis, \emph{{Type IIA AdS(4) compactifications on
  cosets, interpolations and domain walls}},
  \href{http://dx.doi.org/10.1088/1126-6708/2008/07/017}{\emph{JHEP} {\bfseries
  0807} (2008) 017}, [\href{https://arxiv.org/abs/0804.0614}{{\ttfamily
  0804.0614}}].

\bibitem{Apers:2026lgi}
F.~Apers, \emph{{On the DGKT brane dual and its decoupling}},
  \href{http://dx.doi.org/10.1007/JHEP09(2026)157}{\emph{JHEP} {\bfseries 09}
  (2026) 157}, [\href{https://arxiv.org/abs/2601.15093}{{\ttfamily
  2601.15093}}].

\bibitem{Apers:2026ahu}
F.~Apers and N.~S{\'a}nchez~Gonz{\'a}lez, \emph{{Low-energy brane decoupling in
  AdS flux vacua}},  \href{https://arxiv.org/abs/2609.17342}{{\ttfamily
  2609.17342}}.

\bibitem{Aggarwal:2026jan}
A.~Aggarwal, F.~Apers and F.~Farakos, \emph{{G2 resolutions and backtracking in
  scale-separated AdS$_3$}},
  \href{https://arxiv.org/abs/2610.13586}{{\ttfamily 2610.13586}}.

\bibitem{Apers:2025pon}
F.~Apers, M.~Montero and I.~Valenzuela, \emph{{Backtracking AdS flux vacua}},
  \href{http://dx.doi.org/10.1007/JHEP03(2026)161}{\emph{JHEP} {\bfseries 03}
  (2026) 161}, [\href{https://arxiv.org/abs/2506.03314}{{\ttfamily
  2506.03314}}].

\bibitem{Arboleya:2026irl}
{\'A}.~Arboleya, A.~Guarino, C.~Rold{\'a}n-Dom{\'\i}nguez and G.~Sudano,
  \emph{{On the branes behind scale-separated AdS$_{3}$ flux vacua}},
  \href{http://dx.doi.org/10.1007/JHEP09(2026)279}{\emph{JHEP} {\bfseries 09}
  (2026) 279}, [\href{https://arxiv.org/abs/2606.14469}{{\ttfamily
  2606.14469}}].

\bibitem{Bachas:2011xa}
C.~Bachas and J.~Estes, \emph{{Spin-2 spectrum of defect theories}},
  \href{http://dx.doi.org/10.1007/JHEP06(2011)005}{\emph{JHEP} {\bfseries 06}
  (2011) 005}, [\href{https://arxiv.org/abs/1103.2800}{{\ttfamily 1103.2800}}].

\bibitem{Tseytlin:1996bh}
A.~A. Tseytlin, \emph{{Harmonic superpositions of M-branes}},
  \href{http://dx.doi.org/10.1016/0550-3213(96)00328-8}{\emph{Nucl. Phys. B}
  {\bfseries 475} (1996) 149--163},
  [\href{https://arxiv.org/abs/hep-th/9604035}{{\ttfamily hep-th/9604035}}].

\bibitem{Brown:1986nw}
J.~D. Brown and M.~Henneaux, \emph{{Central Charges in the Canonical
  Realization of Asymptotic Symmetries: An Example from Three-Dimensional
  Gravity}}, \href{http://dx.doi.org/10.1007/BF01211590}{\emph{Commun. Math.
  Phys.} {\bfseries 104} (1986) 207--226}.

\bibitem{Bobev:2025yxp}
N.~Bobev, H.~Paul and F.~Revello, \emph{{Holographic Constraint on Scale
  Separation}}, \href{http://dx.doi.org/10.1103/8bj1-yn3y}{\emph{Phys. Rev.
  Lett.} {\bfseries 136} (2026) 181601},
  [\href{https://arxiv.org/abs/2512.11031}{{\ttfamily 2512.11031}}].

\bibitem{Macpherson:2024qfi}
N.~T. Macpherson, P.~Merrikin and R.~Stuardo, \emph{{Circle compactifications
  of Minkowski$_{D}$ solutions, flux vacua and solitonic branes}},
  \href{http://dx.doi.org/10.1007/JHEP08(2025)143}{\emph{JHEP} {\bfseries 08}
  (2025) 143}, [\href{https://arxiv.org/abs/2412.15102}{{\ttfamily
  2412.15102}}].

\bibitem{Morris:1988cz}
M.~S. Morris and K.~S. Thorne, \emph{{Wormholes in space-time and their use for
  interstellar travel: A tool for teaching general relativity}},
  \href{http://dx.doi.org/10.1119/1.15620}{\emph{Am. J. Phys.} {\bfseries 56}
  (1988) 395--412}.

\bibitem{Bergshoeff:1998bs}
E.~Bergshoeff and J.~P. van~der Schaar, \emph{{On M nine-branes}},
  \href{http://dx.doi.org/10.1088/0264-9381/16/1/002}{\emph{Class. Quant.
  Grav.} {\bfseries 16} (1999) 23--39},
  [\href{https://arxiv.org/abs/hep-th/9806069}{{\ttfamily hep-th/9806069}}].

\bibitem{Hull:2005hk}
C.~M. Hull and R.~A. Reid-Edwards, \emph{{Flux compactifications of string
  theory on twisted tori}},
  \href{http://dx.doi.org/10.1002/prop.200900076}{\emph{Fortsch. Phys.}
  {\bfseries 57} (2009) 862--894},
  [\href{https://arxiv.org/abs/hep-th/0503114}{{\ttfamily hep-th/0503114}}].

\bibitem{Hull:2006tp}
C.~M. Hull and R.~A. Reid-Edwards, \emph{{Flux compactifications of M-theory on
  twisted Tori}},
  \href{http://dx.doi.org/10.1088/1126-6708/2006/10/086}{\emph{JHEP} {\bfseries
  10} (2006) 086}, [\href{https://arxiv.org/abs/hep-th/0603094}{{\ttfamily
  hep-th/0603094}}].

\end{thebibliography}\endgroup

\end{document}